# Conditional uncertainty quantification and reliability analysis of corrosion initiation time for reinforcing steel under chloride ingress: A PCE-KCQ method

Feng Wu[2], Xuanlong Wu[2], Shizhong Liang[2], Jianhua Pang[1*], Yansong Guo[2]

[1] Naval Architecture and Shipping College, Guangdong Ocean University, Zhanjiang, China

[2] State Key Laboratory of Structural Analysis, Optimization and CAE Software for Industrial Equipment, School of Mechanics and Aerospace Engineering, Dalian University of Technology, Dalian, China

[*] Corresponding author. E-mail address: njpjh@sina.com (J. H. Pang).

## Abstract

Chloride-induced corrosion of reinforcing steel is a primary cause of durability deterioration in concrete structures, and the corrosion initiation time is a key index for durability assessment and maintenance decision-making. In practice, parameters such as the diffusion coefficient and surface chloride concentration are random, which makes the corrosion initiation time uncertain. Unconditional analysis yields widely dispersed results that can hardly support maintenance decisions for a specific component. Field inspection provides chloride concentrations at measurement points, enabling the use of measured information to assess the corrosion initiation time. This paper therefore proposes a PCE-KCQ conditional uncertainty quantification method that combines polynomial chaos expansion (PCE) with the key conditional quotient (KCQ). Response-guided principal components (RGPC) are used to extract key measurement information that strongly affects the response; PCE builds a surrogate for the random response and the measurement-point concentrations; and KCQ theory gives computational formulas for the conditional probability density, conditional mean and conditional standard deviation. The offline sample library and online conditional assessment are decoupled, enabling efficient evaluation of response statistics under known measurements. Numerical examples show that PCE-KCQ yields conditional mean, standard deviation and reliability close to the reference solution with much lower cost. Compared with unconditional quantification, measurement information reduces the conditional standard deviation by about 57%-87%. In a three-dimensional beam example with target reliability 0.90, the maintenance trigger time given by PCE-KCQ is about 10.5 years later than the unconditional result, providing a more specific basis for durability assessment and maintenance decisions.

**Keywords:** chloride diffusion, corrosion initiation time of reinforcing steel, conditional uncertainty quantification, PCE-KCQ, sparse polynomial chaos expansion

# 1 Introduction

Concrete structures in the splash and tidal zones of marine environments are exposed to chloride ingress for long periods. The resulting corrosion of steel reinforcement is a major cause of durability deterioration[1-3] and increases maintenance costs[4,5]. Chloride ions diffuse in concrete and gradually accumulate at the steel surface. When the concentration at the steel surface reaches the critical chloride concentration, the passive film is destroyed and corrosion begins[2,6]. Therefore, the corrosion initiation time $t_{\mathrm{cr}}$ is a key indicator for assessing the durability of concrete structures. Its prediction also provides an important basis for scheduling inspection and maintenance. The value of $t_{\mathrm{cr}}$ is controlled by parameters such as the diffusion coefficient, surface concentration, concrete cover thickness, critical chloride concentration, and age factor[7]. In engineering practice, these parameters are affected by variability in materials, construction, and exposure environment[8,9]. These parameters are random, so $t_{\mathrm{cr}}$ is uncertain. In reliability analysis, for a given service life $T$, the reliability against corrosion initiation can be expressed as $R(T) = P(t_{\mathrm{cr}} > T)$, where $P(\cdot)$ denotes probability[5,10].

If no site-specific measurement information is introduced, the probability distribution and statistics of $t_{\mathrm{cr}}$ are computed only from the diffusion model and the parameter distributions. This is called unconditional uncertainty quantification. It does not use measured information from the specific member. Therefore, the resulting probability distribution of $t_{\mathrm{cr}}$ may still be highly dispersed. If the distribution range is wide, it is difficult to determine the inspection and maintenance timing of the specific member from this distribution alone. However, field inspection can obtain chloride concentrations at different depths in concrete. These concentrations reflect the actual corrosion state of the member at the inspection time. Sampling and measurement cannot completely avoid errors. Thus, measured concentrations may differ from true concentrations at the measurement points[11-13]. This difference is the measurement error. It can be described by a random variable and its probability distribution. In recent years, more studies have used measured concentrations to update reliability or maintenance decisions[14,15]. Given measured concentrations, the probability distribution and statistics of $t_{\mathrm{cr}}$ are called conditional uncertainty quantification. The corresponding corrosion-initiation reliability is called conditional reliability.

The methods commonly used for unconditional uncertainty quantification include Monte Carlo (MC), Quasi-Monte Carlo (QMC), stochastic perturbation, stochastic collocation, and polynomial chaos expansion (PCE). MC estimates response statistics by independent random sampling. It is simple to implement, but high accuracy usually requires many samples. Solving the diffusion model for each sample is costly[16]. QMC replaces independent random samples with low-discrepancy point sets. It improves the efficiency of integral estimation, but its performance depends on the smoothness of the response and the problem dimension[16]. Stochastic perturbation expands the response around the parameter mean. The expansion coefficients give approximate mean and variance. This method is essentially a local approximation. Its accuracy decreases when parameter variability is large or nonlinearity is strong[17,18]. Stochastic collocation computes the response at selected points and constructs a non-intrusive approximation by interpolation or projection. However, the number of full-tensor integration points grows rapidly with the stochastic dimension. High-dimensional problems are therefore expensive[18,19]. PCE represents the response as an orthogonal polynomial expansion. The mean and variance can be obtained analytically from the spectral coefficients. The probability density can be estimated by sampling the surrogate. Sparse-grid projection or least squares can reduce the number of model solves needed to build the PCE surrogate[20-22]. Another type of method directly solves the response probability density. Examples include the probability density evolution method[23,24] and the direct probability integral method[25]. These methods avoid moment approximations of the response. All these methods take the parameter distributions as input and do not use measured information from the specific member. To evaluate the response distribution given measured values, a conditional uncertainty quantification method is still needed.

A common approach to conditional uncertainty quantification is to invert the parameters from measurement information. This gives the posterior distribution of the random parameters. The conditional response distribution is then computed from this posterior distribution by an uncertainty quantification method[26-28]. However, parameter inversion is often ill-posed. It is limited by the number of measurement points, measurement depth, and measurement noise. Different parameter combinations may produce very similar chloride concentrations at the measurement points. Thus, multiple parameter sets may explain the same measurements, and the parameter solution is not unique. Small perturbations in measurement error may also cause large changes in inversion results[26]. Even if the parameter distribution is obtained, it is often not a simple uniform or Gaussian distribution. It may be strongly correlated or multimodal. Sampling such distributions is difficult[29] and usually requires a large computational effort. Therefore, a method that does not explicitly invert parameters is needed. Such a method should directly use measurement information to evaluate the conditional response distribution.

Refs. [30-32] proposed and developed the key conditional quotient (KCQ) method. It uses measurement information directly for conditional uncertainty quantification without explicit parameter inversion. The method is based on the principle of probability conservation. It extracts key conditions closely related to the target response from measurement information. It combines the parameter probability distribution, diffusion model, and measurement error model. Then it expresses the conditional probability density, mean, and variance of the response under given key measurement conditions as quotient forms. Both the numerator and denominator are integrals. Using the same set of parameter samples and the measurement error probability density, the conditional statistics can be estimated directly. No explicit posterior distribution of the parameters is needed. KCQ has been applied to stochastic finite elements, stochastic structural dynamics, and heat conduction problems. However, these studies have not addressed chloride diffusion. Applying KCQ to chloride diffusion with time-varying diffusion coefficients, spatial random fields, three-dimensional geometry, and non-Gaussian correlated measurement errors still faces two challenges. One is key condition extraction. The other is efficient computation of conditional statistics. When the measurement dimension increases or measurement noise decreases, a few samples may dominate the estimate. The effective sample size then decreases. The number of samples required for a given accuracy increases. For two- and three-dimensional random field problems, the cost of a single finite element solve is high. The computation of many samples further increases the burden.

To address these issues, this paper combines key condition extraction with a PCE surrogate model and develops the PCE-KCQ conditional uncertainty quantification method. Key conditions are extracted by the response-guided principal component (RGPC) method proposed in this paper. The method performs principal component decomposition on the covariance matrix of measurement data. It ranks the principal components by the absolute value of their correlation coefficient with the target response. A small number of principal components closely related to the response are selected as key conditions. This reduces the condition dimension and mitigates the domination of a few samples. On this basis, a total-degree truncated sparse PCE approximates the target response and the concentration at each measurement point. Polynomial evaluation replaces a large number of sample-by-sample finite element solves. The offline sample library construction and online conditional evaluation are decoupled. When the stochastic model, surrogate model, measurement layout, measurement error model, and key condition extraction scheme are fixed, different measurement results can share the same offline sample library. The online stage only recomputes the conditional statistics. It does not regenerate surrogate samples or add finite element solves. The conditional reliability is further used to give the maintenance time at a target reliability. The effects of measurement error and the number of key conditions on maintenance decisions are also analyzed.

The remainder of this paper is organized as follows. Section 2 introduces the stochastic chloride diffusion model and the corrosion-initiation reliability. Section 3 introduces the measurement model, the KCQ conditional distribution, the QMC estimation, the computational bottleneck, and the proposed RGPC method. Section 4 introduces the sparse PCE surrogate model and its coefficient determination methods. Section 5 presents the PCE-KCQ method and its computational procedure. Section 6 verifies the proposed method with three numerical examples. Section 7 gives the conclusions.

# 2 Basic theory of stochastic chloride diffusion

This section presents the diffusion equation for chloride transport in concrete and its definite solution conditions. Parameters such as the diffusion coefficient and the surface chloride concentration are treated as uncertain parameters. A stochastic chloride diffusion model is established. On this basis, the corrosion initiation time and reliability are defined, providing a model basis for the conditional uncertainty quantification in Section 3. Unless otherwise stated, scalars are denoted by italic letters. Vectors, such as the spatial position $\boldsymbol{x}$, are denoted by bold lowercase letters. Matrices and second-order tensors are denoted by bold uppercase letters. The transpose is denoted by the superscript $\mathrm{T}$.

## 2.1 Diffusion equation and boundary conditions

This section considers the diffusion of chloride ions in concrete. Secondary transport mechanisms, such as convection and electromigration, are neglected. Chloride migration is assumed to follow Fick's law, so the diffusion flux is proportional to the concentration gradient. Then the chloride concentration $C(\boldsymbol{x},t)$ in the spatial domain $\Omega$ satisfies[2,33]:

$$\frac{\partial C(\boldsymbol{x},t)}{\partial t} = D(t)\nabla^2 C(\boldsymbol{x},t), \qquad \boldsymbol{x} \in \Omega, t > 0, \tag{1}$$

in which, $C$ is the chloride concentration (unit $\mathrm{kg/m^3}$, or expressed as a percentage of the mass of cementitious materials, where cementitious materials refer to the sum of cement and mineral admixtures). $\boldsymbol{x}$ is the spatial position vector. $t$ is time. $\nabla^2 = \nabla \cdot \nabla$ is the Laplace operator. $D(t)$ is the apparent chloride diffusion coefficient (unit $\mathrm{m^2/s}$).

The apparent chloride diffusion coefficient $D(t)$ is an empirical parameter that describes the equivalent transport capacity of chloride ions. It usually reflects the combined effects of time-dependent factors, such as pore densification caused by hydration, chloride binding, and exposure conditions[34]. To include these combined effects in diffusion analysis, $D(t)$ is often expressed in engineering practice as a power-law function that decays with time[35,36]:

$$D(t) = D_0 \left( \frac{t_0}{t} \right)^n, \tag{2}$$

where $D_0$ is the apparent diffusion coefficient at the reference age $t_0$. $n \geq 0$ is the empirical age factor. When $n = 0$, the model reduces to the case of a constant diffusion coefficient. When spatial non-uniformity caused by materials and construction is considered, the reference-age diffusion coefficient varies with spatial position. It is denoted by $D_0(\boldsymbol{x})$. Taking $D(\boldsymbol{x},t) = D_0(\boldsymbol{x})(t_0 / t)^n$, the Eq. (1) is generalized to

$$\frac{\partial C}{\partial t} = \nabla \cdot \left[ D_0(\boldsymbol{x}) \left( \frac{t_0}{t} \right)^n \nabla C \right], \qquad \boldsymbol{x} \in \Omega, t > 0. \tag{3}$$

When $D_0(\boldsymbol{x})$ is treated as a random field, the above equation becomes a stochastic partial differential equation. It can be discretized and solved by the stochastic finite element method[37].

For chloride diffusion problems, previous studies have represented random fields by the Karhunen-Loève (K-L) expansion. They solved the corresponding stochastic equations by the spectral stochastic finite element method[38]. These studies provide a reference for the random field modeling in this paper.

Eqs. (1) and (3) are both second-order parabolic equations. Their solution requires initial conditions and boundary conditions. The chloride concentration distribution inside concrete at the initial time is taken as

$$C(\boldsymbol{x},0) = C_0(\boldsymbol{x}), \qquad \boldsymbol{x} \in \Omega, \tag{4}$$

where $C_0(\boldsymbol{x})$ is the initial chloride concentration distribution. For concrete without chloride, $C_0(\boldsymbol{x}) \equiv 0$ can be taken. Let the boundary be $\partial\Omega = \Gamma_D \cup \Gamma_N \cup \Gamma_R$, where the three parts are mutually disjoint. $\boldsymbol{n}$ is the unit outward normal vector on the boundary. The normal derivative is denoted by $\partial C / \partial \boldsymbol{n} = \nabla C \cdot \boldsymbol{n}$. The three types of boundary conditions are

$$C(\boldsymbol{x},t) = C_s, \qquad \boldsymbol{x} \in \Gamma_D, \tag{5}$$

$$-D(t)\nabla C \cdot \boldsymbol{n} = J_s, \qquad \boldsymbol{x} \in \Gamma_N, \tag{6}$$

$$-D(t)\nabla C \cdot \boldsymbol{n} = h_m \left[ C_{\text{ext}} - C(\boldsymbol{x},t) \right], \qquad \boldsymbol{x} \in \Gamma_R. \tag{7}$$

in which, $C_s$ is the prescribed chloride concentration on the exposed surface. $J_s$ is the prescribed surface flux. $h_m$ is the surface mass transfer coefficient. $C_{\text{ext}}$ is the ambient solution concentration. The three equations correspond to Dirichlet, Neumann and Robin boundary conditions, respectively. The numerical examples in this paper mainly use Dirichlet exposed surfaces and Neumann no-flux surfaces. The arrangement of boundary conditions is shown in Fig. 1.

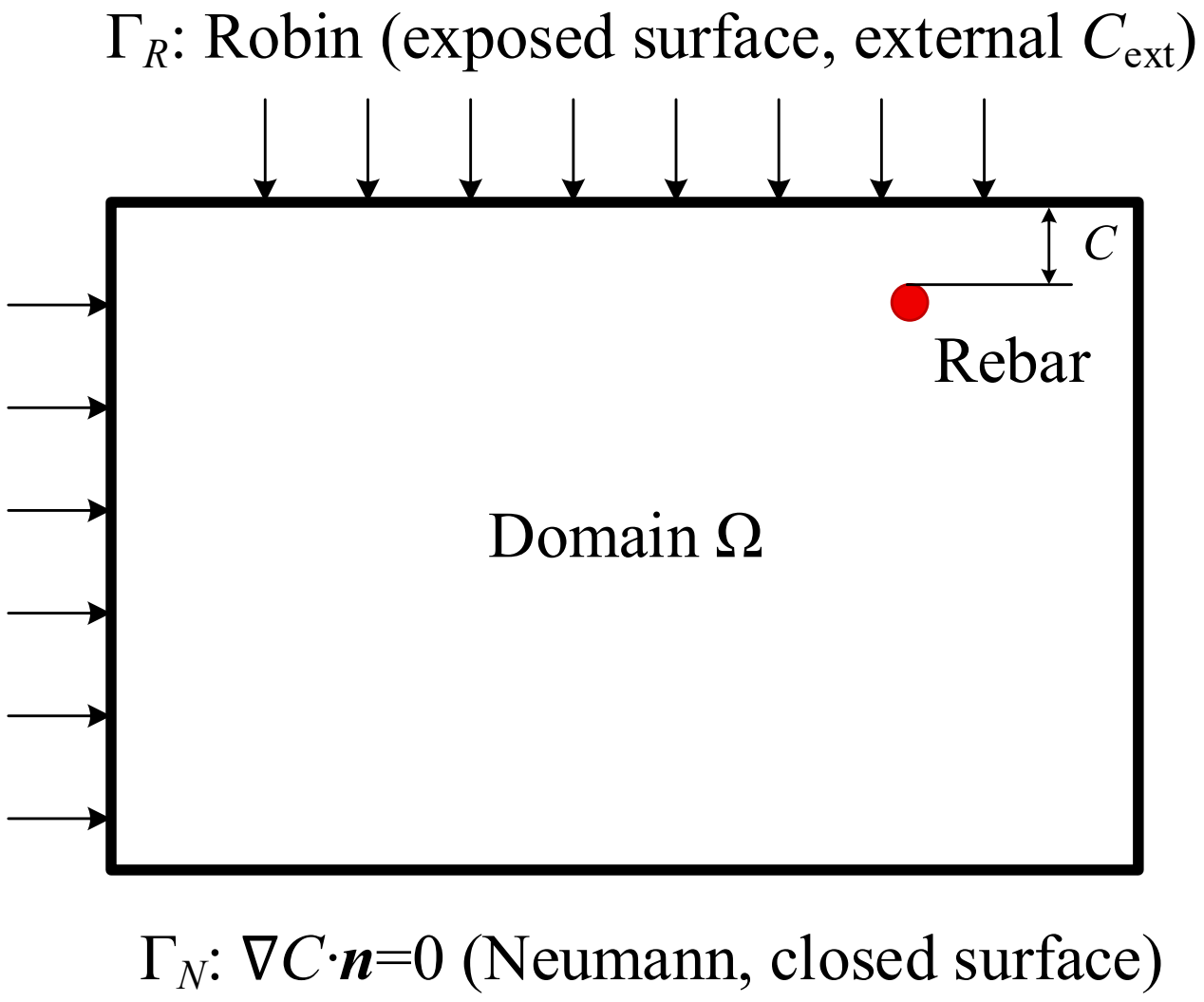

Fig. 1 Schematic of the solution domain and boundary conditions for the chloride diffusion problem; $c$ is the distance from the exposed surface to the steel surface.

## 2.2 Uncertain parameters and response statistics

In engineering practice, parameters in the chloride diffusion model are uncertain because of variability in material properties, construction quality, and exposure environment[7]. These parameters include the diffusion coefficient, surface chloride concentration, concrete cover thickness, critical chloride concentration, and age factor. For convenience, these uncertain parameters are collected into a random vector

$$\boldsymbol{\theta} = (\theta_1, \ldots, \theta_d)^{\mathrm{T}} \in \mathbb{R} \quad . \tag{8}$$

For example, in the one-dimensional Fick model, $\boldsymbol{\theta} = (D_0, C_s, c, C_{\mathrm{cr}}, n)^{\mathrm{T}}$ ($d = 5$). For a spatial random field, $\boldsymbol{\theta}$ denotes the K-L expansion coefficients of the random field. Their joint probability density function is denoted by $p(\boldsymbol{\theta})$.

The chloride concentration $C(\boldsymbol{x}, t; \boldsymbol{\theta})$ is a function of the random vector $\boldsymbol{\theta}$. Therefore, any quantity derived from the concentration, such as the corrosion initiation time, the concentration at a given depth, or the integral of the concentration over depth, is ultimately a function of $\boldsymbol{\theta}$. For convenience, the quantity of concern is uniformly denoted as the response (quantity of interest, QoI).

$$G = G(\boldsymbol{\theta}). \tag{9}$$

For example, $G = t_{\mathrm{cr}}(\boldsymbol{\theta})$ (corrosion initiation time) or $G = C(x^*, t; \boldsymbol{\theta})$ (concentration at depth $x^*$) may be taken. Given the probability density function $p(\boldsymbol{\theta})$, the unconditional mean, variance and probability of the response $G(\boldsymbol{\theta})$ can be expressed as

$$\mu_G = \mathbb{E} \qquad \int_{\mathbb{R}} G(\boldsymbol{\theta}) p(\boldsymbol{\theta}) \mathrm{d}\boldsymbol{\theta}, \tag{10}$$

$$\sigma_G^2 = \mathrm{Var}[G(\boldsymbol{\theta})] = \int_{\mathbb{R}} \left[ G(\boldsymbol{\theta}) - \mu_G \right]^2 p(\boldsymbol{\theta}) \mathrm{d}\boldsymbol{\theta}. \tag{11}$$

$$P\left( G > g \right) = \int_{G(\boldsymbol{\theta}) \geq g} p(\boldsymbol{\theta}) \mathrm{d}\boldsymbol{\theta} \tag{12}$$

One main purpose of stochastic chloride diffusion analysis is to compute the mean and variance given by Eqs. (10) and (11) using various numerical methods, such as the Monte Carlo method and the stochastic perturbation method. When reliability analysis is involved, the probability density function and cumulative distribution function of the response are often also required.

## 2.3 Reliability against corrosion initiation

The corrosion initiation time is a key indicator of structural durability in chloride environments. For a given service life $T$, the reliability $R(T) = P(t_{\mathrm{cr}} > T)$ and the failure probability $P_f(T) = 1 - R(T)$ can support remaining-life assessment, inspection and maintenance scheduling, and reliability-based design[5,10,39].

As shown in Fig. 1, let the distance from the exposed surface to the steel surface be $c$, called the concrete cover thickness. When the chloride concentration at depth $x = c$ gradually accumulates to the critical chloride concentration $C_{\mathrm{cr}}$, the passive film of the steel becomes unstable and corrosion begins. Accordingly, the corrosion initiation time can be defined as

$$t_{\mathrm{cr}} = \inf \left\{ t > 0 : C(c,t) \geq C_{\mathrm{cr}} \right\}, \tag{13}$$

in which, the convention $\inf \varnothing = +\infty$ is adopted. That is, when the concentration never reaches the critical value under the given parameter values, the value is taken as $t_{\mathrm{cr}} = +\infty$. Setting $G = t_{\mathrm{cr}}$, the corrosion initiation reliability $R(T) = P(t_{\mathrm{cr}} > T)$ can be computed from Eq. (12).

On the basis of reliability assessment, the time at which the reliability decreases to a given target reliability $R_{\mathrm{target}}$ can be defined as the maintenance trigger time:

$$t_{\mathrm{maint}} = \inf\{t : R(t) \leq R_{\mathrm{target}}\}. \tag{14}$$

That is, inspection or preventive maintenance is scheduled before this time.

# 3 Conditional uncertainty quantification under measurement conditions

This section discusses conditional uncertainty quantification under measurement conditions. A measurement model is first established. The existing KCQ conditional distribution and QMC estimation are then introduced. Next, the problem of concentration of weights and the resulting decrease in effective sample size is analyzed when KCQ is applied to chloride diffusion. On this basis, the RGPC method of this paper is presented. It reduces concentration of weights by selecting key conditions.

## 3.1 Measurement model

Chloride concentration can be measured by field coring, drilled powder sampling[11], or embedded concentration sensors. Suppose that $m$ measurement points are arranged at depths $x_1,\ldots,x_m$. The measured value at the $j$-th point at measurement time $t$ is written as the sum of the corresponding predicted concentration and the measurement error:

$$z_j = C(x_j,t;\boldsymbol{\theta}) + v_j, \qquad j=1,\ldots,m. \tag{15}$$

The measured values at all measurement points are combined into vector form:

$$\boldsymbol{z} = \boldsymbol{h}(\boldsymbol{\theta}) + \boldsymbol{v}, \tag{16}$$

in which, $\boldsymbol{z} = (z_1,\ldots,z_m)^{\mathrm{T}}$ is the measurement vector. $\boldsymbol{h}(\boldsymbol{\theta}) = (C(x_1,t;\boldsymbol{\theta}),\ldots,C(x_m,t;\boldsymbol{\theta}))^{\mathrm{T}}$ is the vector of predicted concentrations at the corresponding measurement points. $\boldsymbol{v} = (v_1,\ldots,v_m)^{\mathrm{T}}$ is the random measurement error vector.

The probability density function of the measurement error vector $\boldsymbol{v}$ is denoted by $p_v(\cdot)$. If the bounds of the measurement error are known, the error can be treated as uniformly distributed by the maximum entropy principle. If a measurement is taken as the average of several independent measurements, the central limit theorem applies. Then the measurement error approximately follows a zero-mean Gaussian distribution. Its probability density is proportional to:

$$p_v(\boldsymbol{v}) \propto \exp\left(-\frac{1}{2}\boldsymbol{v}^{\mathrm{T}}\boldsymbol{R}_v^{-1}\boldsymbol{v}\right), \tag{17}$$

where $\boldsymbol{R}_v$ is the error covariance matrix, which includes correlations among measurement points. When a few measurements deviate from the mean, the Gaussian distribution underestimates the probability of large deviations. In this case, a Student-$t$ distribution can be used instead. It assigns higher probabilities to large deviations and is more robust to anomalous measurements[40].

## 3.2 Conditional distribution of the KCQ

Different measurement data have different influences on the response estimate. Measurements strongly correlated with the response have a greater influence on the conditional statistics. Redundant or weakly correlated measurements contribute little. Therefore, $N_{\mathrm{key}}$ linear combinations are selected from $m$ measurements as key conditions. The key condition matrix is denoted by $\boldsymbol{P}$, and the key measurement vector by $\boldsymbol{z}_{\text{key}} = \boldsymbol{P}\boldsymbol{z}$. It is assumed here that $\boldsymbol{P}$ is given. Its construction is given in Section 3.4.

Substituting the measurement equation yields:

$$\boldsymbol{z}_{\text{key}} = \boldsymbol{P}\boldsymbol{h}(\boldsymbol{\theta}) + \boldsymbol{P}\boldsymbol{v} = \boldsymbol{h}_{\text{key}}(\boldsymbol{\theta}) + \boldsymbol{P}\boldsymbol{v}, \tag{18}$$

where $\boldsymbol{h}_{\text{key}}(\boldsymbol{\theta}) = \boldsymbol{P}\boldsymbol{h}(\boldsymbol{\theta})$ is the predicted value of the key conditions. $\boldsymbol{P}\boldsymbol{v}$ is the key condition noise vector, with mean $\boldsymbol{P}\boldsymbol{\mu}_v$ and covariance

$$\boldsymbol{R}_{\text{key}} = \boldsymbol{P}\boldsymbol{R}_v\boldsymbol{P}^{\mathrm{T}}. \tag{19}$$

When $\boldsymbol{v}$ follows a Gaussian distribution, $\boldsymbol{P}\boldsymbol{v}$ also follows a Gaussian distribution. Its probability density is

$$p_{\text{key}}\left(\boldsymbol{\xi}\right) = \frac{1}{\sqrt{\left(2\pi\right)^{N_{\text{key}}}\left|\boldsymbol{R}_{\text{key}}\right|}} \exp\left[-\frac{1}{2}\left(\boldsymbol{\xi} - \boldsymbol{P}\boldsymbol{\mu}_v\right)^{\mathrm{T}} \boldsymbol{R}_{\text{key}}^{-1}\left(\boldsymbol{\xi} - \boldsymbol{P}\boldsymbol{\mu}_v\right)\right], \quad \boldsymbol{\xi} \in \mathbb{R} \quad . \tag{20}$$

Given the parameter $\boldsymbol{\theta}$, the conditional probability density of the key measurement is

$$p_{\text{key}}\left(\boldsymbol{z}_{\text{key}} - \boldsymbol{P}\boldsymbol{h}(\boldsymbol{\theta})\right) = p_{\text{key}}\left(\boldsymbol{P}\boldsymbol{v}\right)\Big|_{\boldsymbol{P}\boldsymbol{v} = \boldsymbol{z}_{\text{key}} - \boldsymbol{P}\boldsymbol{h}(\boldsymbol{\theta})}, \tag{21}$$

That is, it is the value of the key condition noise density at the residual. In particular, when $\boldsymbol{P} = \boldsymbol{I}$, the above equation reduces to the density of the original measurement noise $\boldsymbol{v}$.

By the principle of probability conservation[30-32], suppose the response $G = G(\boldsymbol{\theta})$ is completely determined by the parameters $\boldsymbol{\theta}$. Then the joint probability density of $G$ and $\boldsymbol{\theta}$ can be written as:

$$\rho_{G,\boldsymbol{\theta}}(g, \boldsymbol{\theta}) = p(\boldsymbol{\theta})\delta\left(g - G(\boldsymbol{\theta})\right), \tag{22}$$

in which, $\delta(\cdot)$ is the Dirac delta function. Applying the joint density form again to the augmented vector $\left(G, \boldsymbol{z}_{\text{key}}, \boldsymbol{\theta}\right)$ yields

$$\rho_{G,\boldsymbol{z}_{\text{key}},\boldsymbol{\theta}}\left(g, \boldsymbol{z}_{\text{key}}, \boldsymbol{\theta}\right) = p(\boldsymbol{\theta})p_{\text{key}}\left(\boldsymbol{z}_{\text{key}} - \boldsymbol{h}_{\text{key}}(\boldsymbol{\theta})\right)\delta\left(g - G(\boldsymbol{\theta})\right). \tag{23}$$

Integrating Eq. (23) with respect to $\boldsymbol{\theta}$ first gives the joint density of $G$ and $\boldsymbol{z}_{\text{key}}$. Then integrating this joint density with respect to $G$ gives the marginal density of $\boldsymbol{z}_{\text{key}}$. Dividing the joint density by the marginal density yields the conditional probability density of $G$ given the key measurement $\boldsymbol{z}_{\text{key}}$:

$$p_{G|\boldsymbol{z}_{\text{key}}}\left(g\right) = \frac{\int_{\mathbb{R}} p\left(\boldsymbol{\theta}\right)p_{\text{key}}\left(\boldsymbol{z}_{\text{key}} - \boldsymbol{h}_{\text{key}}\left(\boldsymbol{\theta}\right)\right)\delta\left(g - G\left(\boldsymbol{\theta}\right)\right)\mathrm{d}\boldsymbol{\theta}}{\int_{\mathbb{R}} p\left(\boldsymbol{\theta}\right)p_{\text{key}}\left(\boldsymbol{z}_{\text{key}} - \boldsymbol{h}_{\text{key}}\left(\boldsymbol{\theta}\right)\right)\mathrm{d}\boldsymbol{\theta}}, \tag{24}$$

Similarly, the conditional mean and the conditional variance can also be written in quotient form, respectively:

$$\mu_{G|\boldsymbol{z}_{\text{key}}} = \frac{\int_{\mathbb{R}} G(\boldsymbol{\theta})p(\boldsymbol{\theta})p_{\text{key}}\left(\boldsymbol{z}_{\text{key}} - \boldsymbol{h}_{\text{key}}(\boldsymbol{\theta})\right)\mathrm{d}\boldsymbol{\theta}}{\int_{\mathbb{R}} p(\boldsymbol{\theta})p_{\text{key}}\left(\boldsymbol{z}_{\text{key}} - \boldsymbol{h}_{\text{key}}(\boldsymbol{\theta})\right)\mathrm{d}\boldsymbol{\theta}}, \tag{25}$$

$$\sigma_{G|\boldsymbol{z}_{\text{key}}}^{2} = \frac{\int_{\mathbb{R}} \left[ G(\boldsymbol{\theta}) - \mu_{G|\boldsymbol{z}_{\text{key}}} \right]^{2} p(\boldsymbol{\theta}) p_{\text{key}} \left( \boldsymbol{z}_{\text{key}} - \boldsymbol{h}_{\text{key}}(\boldsymbol{\theta}) \right) \mathrm{d}\boldsymbol{\theta}}{\int_{\mathbb{R}} p(\boldsymbol{\theta}) p_{\text{key}} \left( \boldsymbol{z}_{\text{key}} - \boldsymbol{h}_{\text{key}}(\boldsymbol{\theta}) \right) \mathrm{d}\boldsymbol{\theta}}. \tag{26}$$

The numerators and denominators in Eqs. (24)-(26) are integrals that involve only the key measurement $\boldsymbol{z}_{\text{key}}$. Refs. [30-32,41] call this set of expressions the KCQ. In this method, the conditional probability density, conditional mean, and conditional variance are all given by the same weighted integral. The weight is $p_{\text{key}}\left( \boldsymbol{z}_{\text{key}} - \boldsymbol{h}_{\text{key}}(\boldsymbol{\theta}) \right)$, and no explicit inversion of the parameters $\boldsymbol{\theta}$ is required. The mean and variance obtained from the parameter distribution alone, without measurement conditions, are here called unconditional results. Compared with the unconditional results, the distribution of the response $G$ is more concentrated after the key measurement conditions are introduced.

From Eq. (24), when $G(\boldsymbol{\theta}) = t_{\text{cr}}$ is taken, the conditional reliability of the corrosion initiation time $R(t|\boldsymbol{z}_{\text{key}}) = \int_{t}^{+\infty} p_{G|\boldsymbol{z}_{\text{key}}}(g) \mathrm{d}g$ can be further defined. Following the definition in Eq. (14), the time at which the conditional reliability of the corrosion initiation time falls to a given target reliability $R_{\text{target}}$ is defined as the conditional maintenance trigger time

$$t_{\text{maint}}\left( \boldsymbol{z}_{\text{key}} \right) = \inf\left\{ t : R(t|\boldsymbol{z}_{\text{key}}) \leq R_{\text{target}} \right\}. \tag{27}$$

The essential difference between Eq. (27) and Eq. (14) is that the former uses measurement information. It can provide a more refined quantitative basis for maintenance decisions.

## 3.3 Quasi-Monte Carlo estimation and computational bottleneck

The quotient forms in Eqs. (24)-(26) are all high-dimensional integrals that are difficult to evaluate analytically. They are estimated by the QMC method[16,42]. Draw $N$ samples $\left\{ \boldsymbol{\theta}^{(i)} \right\}_{i=1}^{N}$ from the probability density $p(\boldsymbol{\theta})$. Compute the response $G_i = G\left( \boldsymbol{\theta}^{(i)} \right)$ and the key condition prediction $\boldsymbol{h}_{\text{key},i} = \boldsymbol{h}_{\text{key}}\left( \boldsymbol{\theta}^{(i)} \right)$. Then take the weight:

$$w_i = p_{\text{key}}\left( \boldsymbol{z}_{\text{key}} - \boldsymbol{h}_{\text{key},i} \right). \tag{28}$$

The numerators and denominators of Eqs. (25) and (26) are approximated by sample means. This yields the estimates $\hat{\mu}_{G|\boldsymbol{z}_{\text{key}}}$ and $\hat{\sigma}_{G|\boldsymbol{z}_{\text{key}}}^{2}$ of the conditional mean and the conditional variance, respectively:

$$\hat{\mu}_{G|\boldsymbol{z}_{\text{key}}} = \frac{\sum_{i=1}^{N} w_i G_i}{\sum_{i=1}^{N} w_i}, \tag{29}$$

$$\hat{\sigma}_{G|\boldsymbol{z}_{\text{key}}}^{2} = \frac{\sum_{i=1}^{N} w_i \left( G_i - \hat{\mu}_{G|\boldsymbol{z}_{\text{key}}} \right)^{2}}{\sum_{i=1}^{N} w_i}, \tag{30}$$

in which, $\hat{\mu}_{G|\boldsymbol{z}_{\text{key}}}$ and $\hat{\sigma}^2_{G|\boldsymbol{z}_{\text{key}}}$ only provide the first two moments. They are not enough to describe the full conditional distribution. The numerator in Eq. (24) contains a non-smooth Dirac delta function $\delta\left(g - G(\boldsymbol{\theta})\right)$. In numerical calculation, it can be smoothed by a kernel function $K(\cdot)$. Specifically, $\delta\left(g - G(\boldsymbol{\theta})\right)$ is replaced by its smooth approximation $\frac{1}{b} K\left(\frac{g - G(\boldsymbol{\theta})}{b}\right)$, where $b$ is the bandwidth. Substitute the approximation into Eq. (24) and approximate the numerator and denominator by sample means. This gives the kernel density estimate of the weighted samples $\left\{\left(G_i, w_i\right)\right\}_{i=1}^{N}$:

$$\hat{p}_{G|\boldsymbol{z}_{\text{key}}}(g) = \frac{1}{b} \frac{\sum_{i=1}^{N} w_i K\left(\frac{g - G_i}{b}\right)}{\sum_{i=1}^{N} w_i}, \tag{31}$$

where $K(\cdot)$ can be a Gaussian kernel, an Epanechnikov kernel, and so on. The bandwidth $b$ can be selected by the Silverman rule. Integrating Eq. (31) gives the conditional cumulative distribution function:

$$\hat{P}\left(G < g | \boldsymbol{z}_{\text{key}}\right) = \int_{-\infty}^{g} \hat{p}_{G|\boldsymbol{z}_{\text{key}}}(s)\mathrm{d}s = \frac{\sum_{i=1}^{N} w_i \tilde{K}\left(\frac{\text{[illegible]}}{b}\right)}{\sum_{i=1}^{N} w_i}, \tag{32}$$

where $\tilde{K}\text{[illegible]}\int_{-\infty}^{\text{[illegible]}} K(v)\mathrm{d}v$ is the kernel distribution function.

Eqs. (29)-(32) show that all KCQ estimators, including the conditional probability density, conditional mean, conditional variance and conditional cumulative distribution, are weighted sums of the same set of weighted samples. After one sampling run, weighted summation with weights $w_i$ gives these statistics and the conditional probability query at any threshold $g$ simultaneously. No explicit inversion of the parameters $\boldsymbol{\theta}$ is required.

The sample weights differ, so their contributions to the estimate are unequal. Samples with weights much smaller than the maximum have little effect on the estimate. In contrast, a small subset of samples with large weights dominates the estimate. These samples are called effective samples. The Kish effective sample size is used to measure their size:

$$N_{\text{eff}} = \frac{\left(\sum_{i=1}^{N} w_i\right)^2}{\sum_{i=1}^{N} w_i^2}, \tag{33}$$

where $w_i$ is the weight of sample $i$, and $N$ is the total number of samples.

Eq. (33) shows that $N_{\text{eff}}$ depends only on the relative dispersion of the weights. The more uneven the weights, the smaller $N_{\text{eff}}$. If the weights are normalized so that $\sum_{i=1}^{N} w_i = 1$, then $N_{\text{eff}} = N$ when all weights are equal. When one sample has a weight close to $1$ and the other samples have weights close to $0$, $N_{\text{eff}}$ approaches $1$. When $N_{\text{eff}}$ is too small, the weighted samples concentrate on a few samples. The errors of the estimated conditional mean and conditional standard deviation then increase. Therefore, $N_{\text{eff}}$ can be used as an indicator of the accuracy of the weighted estimate.

In the KCQ method, when the measurement noise standard deviation is small or the measurement data are plentiful, the weights rapidly concentrate on a few samples. $N_{\text{eff}}$ then decreases. Each sample corresponds to one finite element solution of the chloride diffusion equation. To reach the same estimation accuracy, the total sample size $N$ often has to increase several-fold or even by orders of magnitude. The computational cost then rises.

In summary, KCQ faces two problems when applied to chloride diffusion. The first is concentration of weights, which reduces $N_{\text{eff}}$. The second is the high cost of finite element computation for each sample. The former is addressed by selecting key conditions to reduce concentration of weights, as described in Section 3.4. The latter reduces the per-sample cost by replacing sample-by-sample finite element solves with a sparse PCE surrogate, as constructed in Section 4. The two measures increase the effective sample size and reduce the per-sample cost, respectively. They must be used together to bring the total computational cost to an acceptable level. Their combination is the PCE-KCQ method of Section 5.

## 3.4 RGPC

To address the decrease in $N_{\text{eff}}$ caused by concentration of weights, key conditions with high information content about the response $G$ must be selected from all measurements. Existing selection strategies fall into two categories. The first category uses the correlation coefficient between each measurement and $G$ as a criterion. It retains measurement points strongly correlated with the response and removes weakly correlated points. This method is physically clear and easy to implement. It also preserves the original spatial positions of the measurement points. However, it considers only the correlation between a single point and the response. It ignores correlations among measurement points, so it may retain several highly correlated points with duplicate information. The second category performs eigendecomposition on the covariance matrix of the measurement data. Using a small number of eigenvectors as a basis, it projects the high-dimensional measurement vector onto low-dimensional principal components. This approach applies principal component analysis (or the K-L expansion) to measurement information compression. It can concentrate information from highly correlated measurement points and reduce dimensionality. However, the principal components lack intuitive physical meaning. They are based only on the variance of the measurement data themselves. Thus, directions with small variance contributions may be lost even when they are important for $G$.

The two types of methods have different emphases, and their applicability depends on the evaluation object and the layout of the measurement points. For example, when the corrosion initiation time at the rebar surface is evaluated, measurement points closer to the rebar usually correlate more strongly with the response. They should be retained as key measurement conditions, so such cases suit correlation-based screening. When the measured values of two measurement points are highly correlated, their information overlaps greatly. They should be merged into one equivalent measurement component, so principal component dimensionality reduction is more suitable in this case. Under high-dimensional measurement conditions, measurement points are often highly correlated with each other, while their correlations with the response may differ greatly. Both situations must be handled at the same time. To this end, this paper proposes the RGPC method. First, a principal component decomposition is performed on the covariance matrix of the measurement data. The principal components are then ranked by their correlation with the response $G$, and the key conditions are selected from them.

Let the measurement error $\boldsymbol{v}$ and the predicted concentration $\boldsymbol{h}(\boldsymbol{\theta})$ be independent. Their means are $\boldsymbol{\mu}_v$ and $\boldsymbol{\mu}_h$, and their covariances are $\boldsymbol{R}_v$ and $\boldsymbol{R}_h$, respectively. The mean and covariance of the measurement vector $\boldsymbol{z} = \boldsymbol{h}(\boldsymbol{\theta}) + \boldsymbol{v}$ can be expressed as:

$$\boldsymbol{\mu}_z = \boldsymbol{\mu}_h + \boldsymbol{\mu}_v, \qquad \boldsymbol{R}_z = \boldsymbol{R}_h + \boldsymbol{R}_v, \tag{34}$$

where $\boldsymbol{R}_z$ is the covariance matrix of the measurement data. This equation shows that the covariance of the measurement data is the sum of the covariance of the predicted concentration and the covariance of the measurement noise. An eigen-decomposition of $\boldsymbol{R}_z$ gives:

$$\boldsymbol{R}_z \boldsymbol{\chi}_i = \lambda_i \boldsymbol{\chi}_i, \qquad \boldsymbol{\chi}_i^{\mathrm{T}} \boldsymbol{\chi}_j = \delta_{ij}, \qquad \lambda_1 \geq \lambda_2 \geq \cdots \qquad 0, \tag{35}$$

where $\lambda_i$ and $\boldsymbol{\chi}_i$ are the $i$-th eigenvalue and the unit eigenvector, and $\delta_{ij}$ is the Kronecker delta. Since $\boldsymbol{R}_z$ is a symmetric matrix, its eigenvectors form a complete orthonormal basis. The measurement vector can be expanded as:

$$\boldsymbol{z} = \sum_{i=1}^{m} \zeta_i \boldsymbol{\chi}_i, \qquad \zeta_i = \boldsymbol{\chi}_i^{\mathrm{T}} \boldsymbol{z}, \tag{36}$$

where $\zeta_i$ is called the $i$-th principal component.

All $m$ principal components are usually taken as candidates. When $m$ is large, the first $N_c$ principal components can be retained according to the cumulative variance contribution ratio:

$$\kappa(N_c) = \frac{\sum_{i=1}^{N_c} \lambda_i}{\sum_{i=1}^{m} \lambda_i} \geq \kappa_0, \tag{37}$$

where $\kappa_0$ is a given threshold, for example 0.95 or 0.99. The variance contribution ratio reflects only the variance share of the principal component itself and is unrelated to the response $G$. When truncating by the threshold, the correlation of the discarded directions with $G$ should also be checked. This avoids missing directions that have small variance but strong correlation.

After the candidate principal components are determined, they are ranked by their correlation with the response $G$. The correlation coefficient between the $i$-th principal component $\zeta_i$ and $G$ is defined as:

$$\varrho \quad \frac{\mathrm{Cov}\left(\zeta_i, G\right)}{\sqrt{\mathrm{Var}\left(\zeta_i\right)\mathrm{Var}\left(G\right)}} = \frac{\boldsymbol{\chi}_i^{\mathrm{T}} \boldsymbol{R}_{Gh}}{\sqrt{\lambda_i \,\mathrm{Var}\left(G\right)}}, \tag{38}$$

where $\boldsymbol{R}_{Gh} = \mathrm{Cov}\left[\boldsymbol{h}(\boldsymbol{\theta}), G(\boldsymbol{\theta})\right]$. Since $\boldsymbol{v}$ and $\boldsymbol{\theta}$ are independent, we have $\mathrm{Cov}\left(\zeta_i, G\right) = \boldsymbol{\chi}_i^{\mathrm{T}} \boldsymbol{R}_{Gh}$ and $\mathrm{Var}\left(\zeta_i\right) = \lambda_i$. Sort in descending order of $|\varrho$, and take the first $N_{\mathrm{key}}$ principal components as key conditions. Alternatively, a threshold $\varrho$ can be given, and all principal components satisfying $|\varrho \quad \varrho$ are taken.

The index set of the selected principal components is denoted as:

$$\mathcal{K} \qquad \varrho \quad \varrho \qquad \varrho \quad , \tag{39}$$

The corresponding eigenvectors form the key condition matrix. Projecting the measurement vector onto this matrix gives the key measurement vector:

$$\boldsymbol{P} = \left(\boldsymbol{\chi}_{i_1}, \boldsymbol{\chi}_{i_2}, \ldots, \boldsymbol{\chi}_{i_{N_{\mathrm{key}}}}\right)^{\mathrm{T}}, \qquad \boldsymbol{z}_{\mathrm{key}} = \left(\zeta_{i_1}, \zeta_{i_2}, \ldots, \zeta_{i_{N_{\mathrm{key}}}}\right)^{\mathrm{T}} = \boldsymbol{P}\boldsymbol{z}, \tag{40}$$

where $\boldsymbol{P}$ is the key condition matrix of $N_{\mathrm{key}} \times m$, and each row corresponds to one key condition direction. When $N_{\mathrm{key}} = 1$, $\boldsymbol{z}_{\mathrm{key}}$ reduces to a scalar key condition. When the candidate set includes all principal components and $N_{\mathrm{key}} = m$, $\boldsymbol{P}$ is an orthogonal matrix. This is equivalent to using all measurement information.

After $\boldsymbol{P}$ is obtained from Eq. (40), the covariance of the key condition noise and the conditional probability density are still computed with the formulas of Section 3.2. RGPC screens within the orthogonal principal component space. It avoids redundant measurement points and explicitly accounts for measurement noise. Ranking by response correlation avoids retaining directions unrelated to $G$. $\boldsymbol{P}$ depends only on $\boldsymbol{R}_h$, $\boldsymbol{R}_v$ and $\boldsymbol{R}_{Gh}$, and is independent of the specific measured values. It can therefore be precomputed offline. The key conditions $\boldsymbol{z}_{\mathrm{key}}$ obtained from $\boldsymbol{P}$ and the noise statistics $\boldsymbol{P}\boldsymbol{\mu}_v$ and $\boldsymbol{R}_{\mathrm{key}}$ are used in the PCE-KCQ conditional evaluation of Section 5.

# 4 Sparse polynomial chaos expansion surrogate model

The conditional statistics in KCQ require the response and key condition predictions to be computed sample by sample. Each sample corresponds to one finite element solution of the chloride diffusion equation. The cost therefore grows linearly with the number of samples. To reduce this cost, this section adopts a PCE surrogate model in place of sample-by-sample finite element analysis. A sparse basis with total-degree truncation is used, and the coefficients are determined by sparse-grid projection or least squares.

## 4.1 PCE

Common surrogate models include Gaussian process regression and polynomial chaos expansion[20,43]. PCE has spectral convergence. Its expansion coefficients provide analytical expressions for the mean and variance of the response[44]. Therefore, PCE is suitable for constructing a surrogate for the response $G$. It is used here to replace sample-by-sample finite element solutions.

From Eq. (9), the response $G$ is a function of the random vector $\boldsymbol{\theta}$. For inputs with general distributions, a multivariate isoprobabilistic transformation such as the Rosenblatt transformation[45] can map them to standard variables $\boldsymbol{\xi} \in [-1,1]^d$. For uniform inputs, this transformation is the identity transformation. After the transformation, $G$ becomes a function $G(\boldsymbol{\xi})$ of $\boldsymbol{\xi}$. The components of $\boldsymbol{\xi}$ are independent and uniformly distributed on $[-1,1]$. Therefore, Legendre polynomials form a set of basis functions orthogonal with respect to this distribution. Expanding $G(\boldsymbol{\xi})$ in this basis[46] gives:

$$G(\boldsymbol{\xi}) = \sum_{\boldsymbol{\alpha}} a_{\boldsymbol{\alpha}} \Psi_{\boldsymbol{\alpha}}(\boldsymbol{\xi}), \tag{41}$$

where $\Psi_{\boldsymbol{\alpha}}$ is the basis function, and $a_{\boldsymbol{\alpha}}$ are the expansion coefficients to be determined.

In Eq. (41), the basis functions are indexed by a multi-index. Each component $\xi_i$ of the random vector $\boldsymbol{\xi} = (\xi_1, \ldots, \xi_d)$ corresponds to a one-dimensional Legendre polynomial, whose order is denoted by $\xi_i$. These $d$ orders form the multi-index $\boldsymbol{\alpha} = (\alpha_1, \ldots, \alpha_d)$, where $\alpha_i$ is a non-negative integer. Given $\boldsymbol{\alpha}$, the basis function $\Psi_{\boldsymbol{\alpha}}$ can be written as

$$\Psi_{\boldsymbol{\alpha}}(\boldsymbol{\xi}) = \psi_{\alpha_1}(\xi_1) \psi_{\alpha_2}(\xi_2) \cdots \quad , \tag{42}$$

where $\psi_m$ is the $m$-th one-dimensional Legendre polynomial. From Eq. (42), $\Psi_{\boldsymbol{\alpha}}$ is the product of $d$ one-dimensional polynomials. Its total degree is defined as

$$|\boldsymbol{\alpha}| = \alpha_1 + \alpha_2 + \cdots \quad . \tag{43}$$

The first few one-dimensional Legendre polynomials are $\psi_0(\xi) = 1$, $\psi_1(\xi) = \xi$, $\psi_2(\xi) = \frac{1}{2}(3\xi^2 - 1)$ and $\psi_3(\xi) = \frac{1}{2}(5\xi^3 - 3\xi)$. Higher orders are generated by the following three-term recurrence relation:

$$\psi_{m+1}(\xi) = \frac{2m+1}{m+1} \xi \psi_m(\xi) - \frac{m}{m+1} \psi_{m-1}(\xi). \tag{44}$$

Eq. (41) is usually an infinite series. Truncating by total degree and retaining all terms with

$|\boldsymbol{\alpha}| \leq p$ gives:

$$\mathcal{A} \qquad\qquad \boldsymbol{\alpha}| \leq p\}, \tag{45}$$

Substituting Eq. (45) into Eq. (41) gives:

$$G(\boldsymbol{\xi}) \approx \hat{G}(\boldsymbol{\xi}) = \sum_{\boldsymbol{\alpha} \in \mathcal{A}} a_{\boldsymbol{\alpha}} \Psi_{\boldsymbol{\alpha}}(\boldsymbol{\xi}). \tag{46}$$

The number of basis functions in Eq. (46) is:

$$|\mathcal{A} \qquad \frac{(\quad + d)!}{p!d!}. \tag{47}$$

The truncation in Eq. (45) reduces the number of basis functions from the full-tensor value $(p+1)^d$ to $|\mathcal{A}$ . The term sparse in this paper refers only to this total-degree truncation. It is independent of whether projection or least squares is used to determine the coefficients.

## 4.2 Determination of coefficients

The PCE coefficients can be determined by projection or least squares[20,22]. The projection method uses the orthogonality of the basis functions. The least-squares method directly fits the coefficients to sample values. Both are standard methods for determining PCE coefficients.

### 4.2.1 Projection method

From Eq. (47), Eq. (46) contains $|\mathcal{A}$ undetermined coefficients. In the projection method, the coefficients are given by weighted integrals of the basis functions. Following the standard notation of orthogonal polynomials, with the probability density $p(\xi)$ of the standard variable as the weight, the one-dimensional inner product is:

$$\langle f, g \rangle = \int_{-1}^{1} f(\xi) g(\xi) p(\xi) \mathrm{d}\xi. \tag{48}$$

From Eq. (48) and Eq. (42), the $d$-dimensional inner product factorizes dimension by dimension. Basis functions with different multi-indices satisfy:

$$\langle \Psi_{\boldsymbol{\alpha}}, \Psi_{\boldsymbol{\beta}} \rangle = \gamma_{\boldsymbol{\alpha}} \delta_{\boldsymbol{\alpha\beta}}, \qquad \gamma_{\boldsymbol{\alpha}} = \prod_{i=1}^{d} \gamma_{\alpha_i}, \tag{49}$$

where $\delta_{\boldsymbol{\alpha\beta}}$ is the Kronecker delta, which equals 1 if and only if $\boldsymbol{\alpha} = \boldsymbol{\beta}$. For the Legendre basis, $\gamma_m = 1/(2m+1)$.

Taking the inner product of both sides of Eq. (41) with $\Psi_{\boldsymbol{\alpha}}$, and using Eq. (49), gives $a_{\boldsymbol{\alpha}} \gamma_{\boldsymbol{a}} = \langle G, \Psi_{\boldsymbol{\alpha}} \rangle$. Substituting Eq. (48) into the above equation gives:

$$a_{\boldsymbol{\alpha}} = \frac{1}{\gamma_{\boldsymbol{\alpha}}} \langle G, \Psi_{\boldsymbol{\alpha}} \rangle = \frac{1}{\gamma_{\boldsymbol{\alpha}}} \int G(\boldsymbol{\xi}) \Psi_{\boldsymbol{\alpha}}(\boldsymbol{\xi}) p(\boldsymbol{\xi}) \mathrm{d}\boldsymbol{\xi}. \tag{50}$$

Eq. (50) is an $d$-dimensional integral, which usually requires numerical quadrature. In one dimension, the Gauss-Legendre rule is used. The $d$-dimensional integral is obtained by tensor products of one-dimensional rules. In Eqs. (46) and (42), the total degree of the polynomials does not exceed $p$. Thus, the total degree of the approximate integrand in Eq. (50) does not exceed $2p$. Then $n = p+1$ integration points per dimension give an exact result, and the total number of integration points is

$$N_{\text{tensor}} = (p+1)^d . \tag{51}$$

$N_{\text{tensor}}$ grows exponentially with the dimension $d$. To reduce the number of integration points, the Smolyak sparse-grid method is used[47]. One-dimensional rules at different levels are combined. Only tensor-product blocks whose level sum is bounded are retained. With level $\ell$ , the number of integration points is denoted by

$$N_{\text{SG}}(d, \ell \quad \mathcal{S} \quad , \tag{52}$$

where $\mathcal{S}$ is the set of integration points of the $\ell$-level sparse grid. Table 1 lists the number of basis functions, the number of sparse-grid integration points, and the number of full-tensor integration points for $d = 5$. For the same $p$, the number of sparse-grid integration points is notably smaller than that of full-tensor integration points.

Table 1 Number of basis functions, sparse-grid integration points, and full-tensor integration points for $d = 5$

| Total numbers $p$ | Number of basis functions $\vert \mathcal{A}$ | Number of sparse-grid integration points $N_{\text{SG}}$ | Number of full-tensor integration points $(p+1)^d$ |
| --- | --- | --- | --- |
| 2 | 21 | 61 | 243 |
| 3 | 56 | 241 | 1024 |
| 4 | 126 | 781 | 3125 |

### 4.2.2 Least-squares method

The least-squares method fits the coefficients to samples. Let the sampling points be $\boldsymbol{\xi}^{(1)}, \ldots, \boldsymbol{\xi}^{(N_{\text{s}})}$, with corresponding response values $f_i = G(\boldsymbol{\xi}^{(i)})$. Denote the elements of the design matrix $\boldsymbol{\Psi} \in \mathbb{R}^{\quad \mathcal{A}}$ by $\Psi_{i\boldsymbol{\alpha}} = \Psi_{\boldsymbol{\alpha}}(\boldsymbol{\xi}^{(i)})$, the coefficient vector by $\boldsymbol{a} = (a_{\boldsymbol{\alpha}})_{\boldsymbol{\alpha} \in \mathcal{A}}$, and the response vector by $\boldsymbol{f} = (f_1, \ldots, f_{N_{\text{s}}})^{\text{T}}$. The coefficients are given by

$$\min\nolimits_{\boldsymbol{a}} \left\| \boldsymbol{\Psi} \boldsymbol{a} - \boldsymbol{f} \right\|_2^2 \tag{53}$$

The coefficients are determined as follows[21,22,42]. Taking the gradient of $\boldsymbol{a}$ and setting it to zero gives the normal equation.

$$(\boldsymbol{\Psi}^{\text{T}} \boldsymbol{\Psi}) \boldsymbol{a} = \boldsymbol{\Psi}^{\text{T}} \boldsymbol{f} . \tag{54}$$

When $\boldsymbol{\Psi}$ has full column rank, this equation gives a unique solution. Usually, $N_{\text{s}}$ is chosen to be larger than the number of basis functions[21,22,42,48], which reduces the risk of column-rank deficiency.

Sampling points can be generated by sampling methods such as low-discrepancy point sets[16,49,50]. This makes the samples more uniformly distributed in the parameter space. The projection method relies on orthogonality and quadrature rules. Its number of integration points grows with the truncation order $p$ and the stochastic dimension $d$. When $p$ is large or the dimension is high, the integration points increase rapidly. The construction and solution costs then rise significantly. Therefore, the projection method is more suitable for problems with low dimension and small $p$. The least-squares method only requires $N_s$ sampling points and the solution of a linear system. The number of sampling points can be chosen according to the accuracy requirement. Thus, it is more flexible when $p$ is large or the dimension is high. The choice between the two methods can be made according to the stochastic dimension, truncation order, and available number of sampling points[21,42].

# 5 PCE-KCQ conditional uncertainty quantification

Section 3 introduced the basic theory of the KCQ method and proposed the RGPC method for extracting key measurement information. Section 4 established a sparse polynomial chaos expansion surrogate, replacing sample-by-sample finite element solutions with polynomial evaluation. This section combines the two to form the PCE-KCQ conditional uncertainty quantification framework.

## 5.1 Formulation of PCE-KCQ conditional uncertainty quantification

PCE-KCQ does not change the conditional statistic formulas of KCQ. It only replaces the response $G$ and the key conditional prediction $\boldsymbol{h}_{\text{key}}$ with PCE surrogates. The sample weights are still computed from the probability density of the key condition. Once the surrogates are built, $G$ and $\boldsymbol{h}_{\text{key}}$ at each sample can be computed by PCE, so the offline stage no longer solves finite element problems sample by sample.

Specifically, the response $G$ is approximated by $\hat{G}(\boldsymbol{\xi})$ in Eq. (46). The key conditional prediction is a linear combination of the concentrations at $m$ measurement points, so surrogates are first built for the measured concentrations. The concentration $C(\boldsymbol{x}_j, t; \cdot)$ at the $j$-th measurement point is treated as a scalar response. It is expanded component by component with the same basis functions as $G$, giving:

$$\boldsymbol{h}(\boldsymbol{\xi}) = \sum_{\boldsymbol{\alpha} \in \mathcal{A}} \boldsymbol{b}_{\boldsymbol{\alpha}} \Psi_{\boldsymbol{\alpha}}(\boldsymbol{\xi}), \tag{55}$$

where $\boldsymbol{b}_{\boldsymbol{\alpha}} = \left( b_{\boldsymbol{\alpha},1}, \ldots, b_{\boldsymbol{\alpha},m} \right)^{\mathrm{T}}$ is the coefficient vector of the $m$ measurement points corresponding to the $\boldsymbol{\alpha}$-th term. Its $j$-th component $b_{\boldsymbol{\alpha},j}$ is the $\boldsymbol{\alpha}$-th term coefficient of the concentration at the $j$-th measurement point. The key conditional prediction is then obtained by applying the key condition matrix determined in Section 3.4, namely $\boldsymbol{h}_{\text{key}}(\boldsymbol{\xi}) = \boldsymbol{P}\boldsymbol{h}(\boldsymbol{\xi})$, without rebuilding the surrogate. Let the value of the key conditional prediction at the $i$-th sample be $\boldsymbol{h}_{\text{key},i} = \boldsymbol{P}\boldsymbol{h}(\boldsymbol{\xi}^{(i)})$. This value and $\hat{G}_i = \hat{G}(\boldsymbol{\xi}^{(i)})$ together form the samples required by the subsequent conditional statistics.

After the surrogate $\boldsymbol{h}$ for the measured concentrations is obtained, the key conditional prediction $\boldsymbol{h}_{\text{key}}$ still needs to be obtained by applying $\boldsymbol{P}$. The matrix $\boldsymbol{P}$ must be constructed by the RGPC method. Constructing $\boldsymbol{P}$ requires computing $\boldsymbol{R}_h$, $\boldsymbol{R}_{Gh}$, and $\mathrm{Var}(G)$. All three quantities can be computed directly from the PCE coefficients, without additional integration points or finite element solutions. Following the definition in Section 3.4, from Eq. (41), Eq. (55), and Eq. (49), we obtain:

$$\boldsymbol{R}_h = \sum_{\substack{\boldsymbol{\alpha} \in \mathcal{A} \\ \boldsymbol{\alpha} \neq \boldsymbol{0}}} \gamma_{\boldsymbol{\alpha}} b_{\boldsymbol{\alpha}} b_{\boldsymbol{\alpha}}^{\mathrm{T}}, \quad \boldsymbol{R}_{Gh} = \sum_{\substack{\mathcal{A} \\ \boldsymbol{\alpha} \neq \boldsymbol{0}}} \gamma_{\boldsymbol{\alpha}} a_{\boldsymbol{\alpha}} b_{\boldsymbol{\alpha}}, \quad \mathrm{Var}(G) = \sum_{\substack{\mathcal{A} \\ \boldsymbol{\alpha} \neq \boldsymbol{0}}} \gamma_{\boldsymbol{\alpha}} a_{\boldsymbol{\alpha}}^2, \tag{56}$$

where $\gamma_{\boldsymbol{\alpha}}$ is computed by Eq. (49). Once these three quantities are obtained from Eq. (56), $\boldsymbol{P}$

can be constructed by the RGPC method. The key conditional noise covariance $\boldsymbol{R}_{\text{key}} = \boldsymbol{P}\boldsymbol{R}_v\boldsymbol{P}^{\text{T}}$ can also be computed at the same time.

After the key conditional prediction is replaced by its PCE surrogate value, the weight of the $i$-th sample is $\hat{w}_i = p_{\text{key}}\left(\boldsymbol{z}_{\text{key}} - \hat{\boldsymbol{h}}_{\text{key},i}\right)$, where $p_{\text{key}}(\cdot)$ is the probability density of the key conditional noise $\boldsymbol{Pv}$ (Eq. (20)), and $\boldsymbol{R}_{\text{key}}$ is evaluated by Eq. (19). Substituting $\hat{w}_i$ and $\hat{G}_i = \hat{G}(\boldsymbol{\xi}^{(i)})$ into Eqs. (29)-(32) yields the four conditional statistics of PCE-KCQ:

$$\hat{\mu}_{G|\boldsymbol{z}_{\text{key}}}^{\text{PCE}} = \frac{\sum_{i=1}^{N} \hat{w}_i \hat{G}_i}{\sum_{i=1}^{N} \hat{w}_i}, \tag{57}$$

$$\left(\hat{\sigma}_{G|\boldsymbol{z}_{\text{key}}}^{\text{PCE}}\right)^2 = \frac{\sum_{i=1}^{N} \hat{w}_i \left(\hat{G}_i - \hat{\mu}_{G|\boldsymbol{z}_{\text{key}}}^{\text{PCE}}\right)^2}{\sum_{i=1}^{N} \hat{w}_i}, \tag{58}$$

$$\hat{p}_{G|\boldsymbol{z}_{\text{key}}}^{\text{PCE}}(g) = \frac{1}{b} \frac{\sum_{i=1}^{N} \hat{w}_i K\left(\frac{g - \hat{G}_i}{b}\right)}{\sum_{i=1}^{N} \hat{w}_i}, \tag{59}$$

$$\hat{P}^{\text{PCE}}\left(G < g \middle| \boldsymbol{z}_{\text{key}}\right) = \frac{\sum_{i=1}^{N} \hat{w}_i \tilde{K}\left(\frac{\text{[illegible]}}{b}\right)}{\sum_{i=1}^{N} \hat{w}_i}, \tag{60}$$

where $K(\cdot)$, $\tilde{K}$ [illegible], and the bandwidth $b$ follow the choices in Section 3. The maintenance trigger time $t_{\text{maint}}$ under $R_{\text{target}}$ can be obtained directly by inverting the conditional cumulative distribution function in Eq. (60). Eqs. (57)-(60) keep the quotient structure of KCQ, with only the weights and weighted quantities replaced by $\hat{w}_i$ and $\hat{G}_i$. The probability conservation relation underlying Eqs. (24)-(26) still holds. The truncation error of PCE enters the conditional statistics through $\hat{w}_i$ and $\hat{G}_i$, and its influence is analyzed in the next section.

## 5.2 Computational procedure

From Eqs. (57)-(60), all four conditional statistics are written as weighted sums. The weights $\hat{w}_i$ depend on the measured values and can be computed only after $\boldsymbol{z}_{\text{key}}$ is given. The weighted quantity $\hat{G}_i$ and the key conditional prediction $\boldsymbol{h}_{\text{key},i}$ depend only on the sample $\boldsymbol{\xi}^{(i)}$, not on the measured values. They can therefore be computed once before measurement. Since the two types of computation depend differently on the measured values, the whole computation can be divided into an offline library-building stage and an online evaluation stage. The offline stage builds the sample library first. The online stage computes only the weights and weighted sums, so the same sample library can be reused for different measured values. The sample library is denoted by

$$\left\{\left(\boldsymbol{h}_{\text{key},i}, \hat{G}_i\right)\right\}_{i=1}^{N}, \qquad \boldsymbol{h}_{\text{key},i} = \boldsymbol{P}\boldsymbol{h}\left(\boldsymbol{\xi}^{(i)}\right), \quad \hat{G}_i = \hat{G}\left(\boldsymbol{\xi}^{(i)}\right), \tag{61}$$

where $\left\{\boldsymbol{\xi}^{(i)}\right\}_{i=1}^{N}$ is drawn from the input probability density $p(\boldsymbol{\xi})$, and $N$ is the size of the sample library. The details and computational costs of the two stages are listed in Table 2. $N_{\text{s}}$ is the number of sampling points used in Section 4 to determine the PCE coefficients. For sparse-grid projection, it is $N_{\text{s}} = N_{\text{SG}}$. For least squares, it is the number of Sobol points. $N_{\text{key}}$ is the number of key conditions determined in Section 3.4.

Table 2 Computational content and computational cost of each PCE-KCQ stage

| Stage | Operation | Computational cost |
| --- | --- | --- |
| Offline I | Solve the diffusion equation at the coefficient sampling points; compute $a_{\boldsymbol{\alpha}}$ $\boldsymbol{b}_{\boldsymbol{\alpha}}$ by the method in Section 4 | $N_{\text{s}}$ finite element solves |
| Offline II | Compute $\boldsymbol{R}_h$ and $\boldsymbol{R}_{Gh}$ from the PCE coefficients; construct $\boldsymbol{P}$ and $\boldsymbol{R}_{\text{key}}$ (Eq. (56)) | Low-dimensional matrix operations |
| Offline III | Draw $N$ samples and generate the sample library by PCE (Eq. (61)) | $N$ PCE evaluations |
| Online I | Given $\boldsymbol{z}_{\text{key}}$, compute the weight $\hat{w}_i$ | $N$ vector operations of dimension $N_{\text{key}}$ |
| Online II | Compute the conditional statistics according to the Eqs. (57)-(60) | $N$ weighted sums |

Table 2 lists the content and computational cost of the five stages. Only offline stage I requires finite element solutions, with $N_{\text{s}}$ runs. Offline stage II involves low-dimensional matrix operations. Offline stage III performs $N$ PCE evaluations. Online stages I and II perform $N$ vector operations and weighted sums. A single finite element solution is far more expensive than a PCE evaluation or a vector operation. Therefore, the main computational cost of PCE-KCQ is $N_{\text{s}}$ finite element solutions. With sparse-grid projection, $N_{\text{s}} = N_{\text{SG}}$ is determined by the truncation order $p$ and the stochastic dimension $d$. With least squares, $N_{\text{s}}$ is the number of selected Sobol points. Whichever way the coefficients are determined, $N_{\text{s}}$ is independent of the sample library size $N$.

PCE-KCQ has two main types of error. The first is the PCE surrogate error. It arises from replacing $G_i$ and $\boldsymbol{h}_{\text{key},i}$ with $\hat{G}_i$ and $\boldsymbol{h}_{\text{key},i}$. It includes errors from series truncation and coefficient estimation. The truncation error decreases as the truncation order $p$ increases. The coefficient estimation error depends on the ratio of the number of sampling points to the number of basis functions[21,22]. The second type is the sampling error. Its magnitude is determined by $N_{\text{eff}}$ (Section 3.3). It can be reduced by increasing the sample library size $N$. The two error types have different sources and different reduction methods. The truncation error and coefficient estimation error can be reduced by adjusting $p$ and the number of sampling points. The sampling error can be reduced by increasing $N$. PCE evaluation is much cheaper than finite element solution. Thus, increasing $N$ only adds a small number of PCE evaluations. It does not significantly increase the total computational cost of PCE-KCQ.

Once the stochastic model, surrogate model, measurement error model, and other components are fixed, different measurement values can share the same offline sample library. The weight $\hat{w}_i = p_{\mathrm{key}}(\boldsymbol{z}_{\mathrm{key}} - \boldsymbol{h}_{\mathrm{key},i})$ here is the probability density of the key condition noise. It is evaluated at the difference between the key condition prediction and the measured value for the $i$-th sample. Measurement information only changes $\boldsymbol{z}_{\mathrm{key}}$, and thus $\hat{w}_i$. The $\boldsymbol{h}_{\mathrm{key},i}$ and $\hat{G}_i$ in the sample library remain unchanged. Therefore, the number of finite element solutions remains $N_{\mathrm{s}}$. It does not increase with the sample library size $N$ or the number of measurements. In this way, PCE-KCQ transfers the sample-by-sample finite element solutions in conditional uncertainty quantification to offline library construction. The online stage only computes the weights and weighted sums[43,51]. This computational structure is the source of the efficiency advantage of PCE-KCQ. Its accuracy and efficiency are verified by three numerical examples in the next section.

# 6 Numerical examples

This section verifies the accuracy of the sparse PCE surrogate and the effectiveness of PCE-KCQ conditional uncertainty quantification through three numerical examples. All computations in this paper were implemented in MATLAB R2026b on a platform with an Intel Core i9-13950HX processor (24 cores, 32 threads), 32 GB of memory, and the Windows 11 operating system.

## 6.1 Example 1: one-dimensional chloride diffusion problem

### 6.1.1 Problem setup

A semi-infinite one-dimensional chloride diffusion problem is considered. The logarithm of the corrosion initiation time $G = \ln(t_{\mathrm{cr}})$ is taken as the random response. The surface chloride concentration $C_s$ and the critical chloride concentration $C_{\mathrm{cr}}$ are taken as random variables. The concrete cover thickness is fixed at $c = 40$ mm, the reference age is $t_0 = 28$ days, and the initial chloride concentration is zero. Let $D_0$, $C_s$, $C_{\mathrm{cr}}$, and $n$ be mutually independent random variables forming the random vector $\boldsymbol{\theta} = (D_0, C_s, C_{\mathrm{cr}}, n)^{\mathrm{T}}$ ($d = 4$). Their statistical properties are listed in Table 3. In this paper, all chloride concentrations (the surface concentration $C_s$, the critical concentration $C_{\mathrm{cr}}$, and the measured concentrations below) are expressed as mass fractions. That is, the mass of chloride as a percentage of the mass of cementitious materials (cement and mineral admixtures)(%).

Table 3 Distributions of uncertain parameters in the one-dimensional chloride diffusion example

| Parameter | Physical meaning | Distribution | Statistical parameters |
| --- | --- | --- | --- |
| $D_0$ | Apparent diffusion coefficient at the reference age | Lognormal | Mean $2 \times 10^{-12}\ \mathrm{m^2/s}$, CV 0.3 |
| $C_s$ | Surface chloride concentration | Uniform | $[0.7\%, 0.9\%]$ |
| $C_{\mathrm{cr}}$ | Critical chloride concentration | Uniform | $[0.36\%, 0.44\%]$ |
| $n$ | Age factor | Uniform | $[0, 0.3]$ |

For the chloride diffusion problem considered in this example, the chloride concentration distribution has an analytical solution[36,52]:

$$C(x,t) = C_0 + (C_s - C_0)\mathrm{erfc}\left(\frac{x}{2\sqrt{\int_0^t D(\tau)\mathrm{d}\tau}}\right), \tag{62}$$

in which, $\mathrm{erfc}(\cdot)$ is the complementary error function. Substituting the above equation into the critical chloride concentration condition and introducing the threshold ratio $\beta = (C_{\mathrm{cr}} - C_0) / (C_s - C_0)$ yields the explicit theoretical solution for $t_{\mathrm{cr}}$

$$t_{\mathrm{cr}} = \left[\frac{c^2(1-n)}{4D_0 t_0^n \left[\mathrm{erfc}^{-1}(\beta)\right]^2}\right]^{1/(1-n)}, \qquad \beta = \frac{C_{\mathrm{cr}} - C_0}{C_s - C_0}, \tag{63}$$

where $\mathrm{erfc}^{-1}$ is the inverse of the complementary error function. When $n = 0$, the above equation reduces to $t_{\mathrm{cr}} = c^2 / \{4D_0[\mathrm{erfc}^{-1}(\beta)]^2\}$. This problem has an analytical solution and is therefore suitable for verifying the accuracy of the PCE method and PCE-KCQ.

### 6.1.2 Accuracy of the PCE surrogate

A sparse PCE surrogate model for $p = 2,3,4$ is built following the method in Section 4. Its accuracy is verified in terms of statistics and pointwise error. First, $N = 2 \times 10^6$ Monte Carlo samples combined with the analytical solution give the mean $\mu_{\mathrm{MC}} = 4.3036$ (with a standard error of about $5 \times 10^{-4}$) and the standard deviation $\sigma_{\mathrm{MC}} = 0.7325$ of $G = \ln(t_{\mathrm{cr}})$. These serve as reference values. The mean and standard deviation of the PCE surrogate are extracted analytically from the spectral coefficients ($\mu_G = a_{\mathbf{0}}$, $\sigma_G^2 = \sum_{\alpha \neq 0} a_\alpha^2 \gamma_\alpha$). Comparing the two gives the relative errors of the mean and standard deviation.

Next, the PCE surrogate $\hat{G}$ is compared pointwise with the analytical solution $G$ at $N_{\mathrm{val}} = 10^4$ independent validation points. This gives the relative $L^2$ error

$$\varepsilon_{L^2} = \sqrt{\frac{\sum_{i=1}^{N_{\mathrm{val}}} (\hat{G}_i - G_i)^2}{\sum_{i=1}^{N_{\mathrm{val}}} (G_i - \bar{G})^2}}, \qquad \bar{G} = \frac{1}{N_{\mathrm{val}}} \sum_{i=1}^{N_{\mathrm{val}}} G_i \tag{64}$$

in which, $\hat{G}_i$ is the prediction of the PCE surrogate at the $i$-th validation point, $G_i$ is the true value of the analytical solution at that point, and $N_{\mathrm{val}}$ is the number of validation points. Both verification results are listed in Table 4.

Table 4 Accuracy of the sparse PCE surrogate (reference values obtained from $N = 2 \times 10^6$ Monte Carlo samples)

| $p$ | Number of sparse-grid integration points $N_{\mathrm{SG}}$ | Number of basis functions | Mean | Standard deviation | Relative error of mean | Relative error of standard deviation | Relative error of $L^2$ |
| --- | --- | --- | --- | --- | --- | --- | --- |
| 2 | 41 | 15 | 4.3036 | 0.7163 | $1.10 \times 10^{-5}$ | $2.22 \times 10^{-2}$ | $1.07 \times 10^{-1}$ |
| 3 | 137 | 35 | 4.3036 | 0.7232 | $6.26 \times 10^{-6}$ | $1.27 \times 10^{-2}$ | $7.29 \times 10^{-2}$ |
| 4 | 385 | 70 | 4.3036 | 0.7261 | $6.15 \times 10^{-6}$ | $8.71 \times 10^{-3}$ | $5.79 \times 10^{-2}$ |

Table 4 shows that the relative error of the mean reaches the order of $10^{-5}$ already at $p = 2$. The relative error of the standard deviation decreases from 2.22% to 0.87% as $p$ increases. The pointwise relative $L^2$ error decreases from $1.07 \times 10^{-1}$ to $5.79 \times 10^{-2}$. The number of sparse-grid integration points $N_{\mathrm{SG}}$ (41, 137, 385) is far smaller than the number of full-tensor integration points of the same order ($3^4 = 81$, $4^4 = 256$, $5^4 = 625$). This shows that the Smolyak sparse grid effectively alleviates the curse of dimensionality. Without measurement constraints, the coefficient of variation of $G$ is about $17\%$. This indicates that the corrosion initiation time still has considerable uncertainty when only the parameter probability distributions are used.

### 6.1.3 Conditional uncertainty quantification and reliability assessment

To further refine the assessment of the uncertainty in corrosion initiation time, chloride concentrations are measured by drilled powder at three depths $x = 10/15/20$ mm within the concrete cover at an age of 20 years. The measurement error is taken as a fixed standard deviation $\sigma_v = 0.02\%$. A fixed set of simulated measurements $z = [0.6352\%, 0.5775\%, 0.4167\%]$ is adopted. Their analytical concentrations under the nominal parameters $D_0 = 2 \times 10^{-12}$, $C_s = 0.8\%$, $C_{\mathrm{cr}} = 0.4\%$, and $n = 0.15$ are $[0.6244\%, 0.5408\%, 0.4619\%]$. The difference between the measured and analytical values is $[+0.0108\%, +0.0367\%, -0.0452\%]$ (about $+0.54\sigma_v, +1.83\sigma_v, -2.26\sigma_v$). This difference is one particular noise realization.

Based on this set of measured values, conditional uncertainty quantification is performed using analytical KCQ and PCE-KCQ ($p = 2, 3, 4$), respectively. The former is based on the analytical solution and the KCQ formulas. The latter is based on the PCE surrogate and the KCQ formulas. In the calculation, the key measurement conditions are extracted by RGPC, and the number of key conditions is taken as $1$. The conditional mean, conditional standard deviation, conditional cumulative distribution function, and conditional probability density function are computed by the corresponding KCQ formulas. The corrosion initiation reliability is defined as the probability that the corrosion initiation time $t_{\mathrm{cr}}$ exceeds the service life $T$.

$$R(T) = P(t_{\mathrm{cr}} > T) = P(G > \ln T) \tag{65}$$

Statistics computed without using measurement information and only from the probability distributions of the parameters are still called unconditional results below. Table 5 lists the response mean, standard deviation, and $R(50)$ and $R(100)$ for the unconditional result, analytical KCQ, and PCE-KCQ ($p = 2, 3, 4$). Values in parentheses are the errors of PCE-KCQ relative to analytical KCQ. The mean and standard deviation in the table are results in the $G = \ln t_{\mathrm{cr}}$ space. Fig. 2 shows the corresponding probability density function and cumulative distribution function.

Table 5 Conditional uncertainty quantification results and corrosion initiation reliability (values in parentheses are the errors of PCE-KCQ relative to analytical KCQ)

| Method | Mean($G$) | Standard deviation($G$) | $R(50)$ | $R(100)$ |
| --- | --- | --- | --- | --- |
| Unconditional result | 4.3036 | 0.7325 | 0.6696 | 0.3340 |
| Analytical KCQ | 4.1598 | 0.3152 | 0.7730 | 0.0828 |
| PCE-KCQ($p = 2$) | $4.1618\,(+0.05\%)$ | $0.3175\,(+0.73\%)$ | $0.7730\,(0.00\%)$ | $0.0860\,(+3.86\%)$ |
| PCE-KCQ($p = 3$) | $4.1575\,(-0.06\%)$ | $0.3192\,(+1.27\%)$ | $0.7680\,(-0.65\%)$ | $0.0843\,(+1.81\%)$ |
| PCE-KCQ($p = 4$) | $4.1588\,(-0.02\%)$ | $0.3159\,(+0.22\%)$ | $0.7707\,(-0.30\%)$ | $0.0827\,(-0.12\%)$ |

As can be seen from Table 5, compared with the analytical KCQ results, the relative error of the conditional mean of PCE-KCQ ($p=2,3,4$) is less than $0.1\%$. The relative error of the conditional standard deviation is less than $1.3\%$, and the relative error of $R(100)$ is about $0.1\% \sim 3.9\%$. As can be seen from Fig. 2, the conditional probability density and conditional cumulative distribution curves computed by PCE-KCQ ($p=2,3,4$) also agree closely with those computed by analytical KCQ.

The mean, standard deviation, and reliability columns of Table 5, together with the conditional probability density and conditional cumulative distribution in Fig. 2, further show the following. After introducing the measurement conditions, the standard deviation decreases from 0.7325 to 0.3152, a reduction of about $57\%$. The conditional probability density is more concentrated, and the conditional cumulative distribution curve is steeper. In terms of reliability, $R(50)$ increases from 0.670 to 0.773, and $R(100)$ decreases from 0.334 to 0.083. This indicates that the measurement information mainly reduces the probability of long-life cases. It increases the reliability at medium life (50 years) and decreases the reliability at long life (100 years). Conversely, for a fixed target reliability $R_{\text{target}}$, the time satisfying $R(t|\boldsymbol{z}_{\text{key}})=R_{\text{target}}$ can be back-calculated from the conditional cumulative distribution. This is the maintenance trigger time defined by Eq. (27). Taking $R_{\text{target}}=0.90$, $t_{\text{maint}}$ is obtained as about 42 years (the 10% quantile of the conditional cumulative distribution). This can serve as a basis for scheduling subsequent inspection and preventive maintenance.

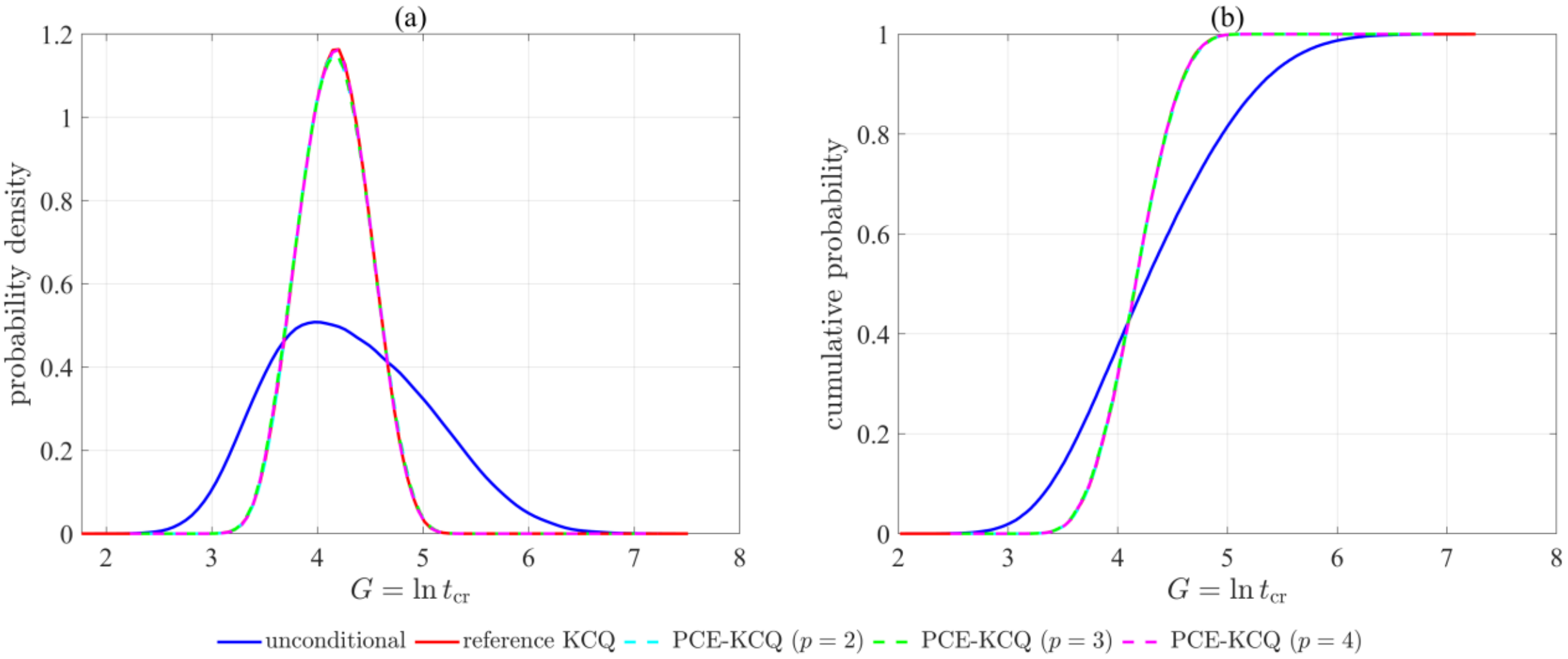

Fig. 2 Unconditional and conditional distributions of response $G=\ln t_{\text{cr}}$: (a) probability density function; (b) cumulative distribution function.

## 6.2 Example 2: two-dimensional corner chloride diffusion with a D0 random field

### 6.2.1 Problem setup

Chloride ingress in engineering structures often occurs on two-dimensional cross sections.

The diffusion coefficient $D_0$ has spatial variability and should be treated as a random field. This example extends Example 1 to two dimensions and considers a $150 \times 150$ mm column cross section. As shown in Fig. 3, the left and bottom edges are exposed to the chloride environment, while the top and right edges are isolated from it. A longitudinal rebar is placed at the lower-left corner. The rebar surface is located at $(c,c)=(40,40)$ mm, and the concrete cover thickness is $c=40$ mm.

The diffusion coefficient follows the age-decay model $D(\boldsymbol{x},t)=D_0(\boldsymbol{x})(t_0/t)^n$, where $D_0(\boldsymbol{x})$ is the reference-age diffusion coefficient, $t_0$ is the reference age, and $n$ is the age factor. Setting $Y(\boldsymbol{x})=\ln D_0(\boldsymbol{x})$, $Y(\boldsymbol{x})$ is a Gaussian field with mean $\mu_{\ln D_0}$ and standard deviation $\sigma_{\ln D_0}$. The covariance function $C_Y$ is of Gaussian type

$$C_Y(\boldsymbol{x},\boldsymbol{x}')=\sigma_{\ln D_0}^2 \exp\left(-\frac{(x-x')^2}{l_x^2}-\frac{(y-y')^2}{l_y^2}\right), \tag{66}$$

where $l_x=l_y=100$ mm. $Y(\boldsymbol{x})$ is expanded by the K-L expansion and truncated to the first $M$ terms:

$$\ln D_0(\boldsymbol{x})=\mu_{\ln D_0}+\sum_{k=1}^{M}\sqrt{\eta_k}\,\phi_k(\boldsymbol{x})\theta_k, \tag{67}$$

where $\mu_{\ln D_0}=\ln \mu_{D_0}-\sigma_{\ln D_0}^2/2$; $\eta_k$ and $\phi_k$ are the $k$-th eigenvalue and eigenfunction of the covariance kernel; and $\theta_k$ are mutually independent standard normal random variables. $M=8$ is determined by the variance ratio criterion $\sum_{k=1}^{M}\eta_k/\sum_{k}\eta_k \geq 95\%$. Table 6 lists $\mu_{D_0}$ and $\mathrm{CV}_{D_0}$. The standard deviation in log space is converted from $\sigma_{\ln D_0}^2=\ln(1+\mathrm{CV}_{D_0}^2)$. When $\mathrm{CV}_{D_0}=0.3$ is taken, $\sigma_{\ln D_0}\approx 0.294$.

Table 6 Parameter settings for the two-dimensional corner chloride diffusion example

| Parameter | Symbol | Value |
| --- | --- | --- |
| Section side length | $L$ | 150 mm |
| Concrete cover thickness (to rebar surface) | $c$ | 40 mm |
| Surface chloride concentration | $C_s$ | 0.8% |
| Critical chloride concentration | $C_{\mathrm{cr}}$ | 0.4% |
| Age factor | $n$ | 0.15 |
| Reference age | $t_0$ | 28 days |
| Mean diffusion coefficient | $\mu_{D_0}$ | $2\times10^{-12}$ $\mathrm{m}^2/\mathrm{s}$ |
| Coefficient of variation of diffusion coefficient | $\mathrm{CV}_{D_0}$ | 0.3 |
| Correlation length | $l_x=l_y$ | 100 mm |
| K-L truncation order | $M$ | 8 (variance ratio about 95%) |

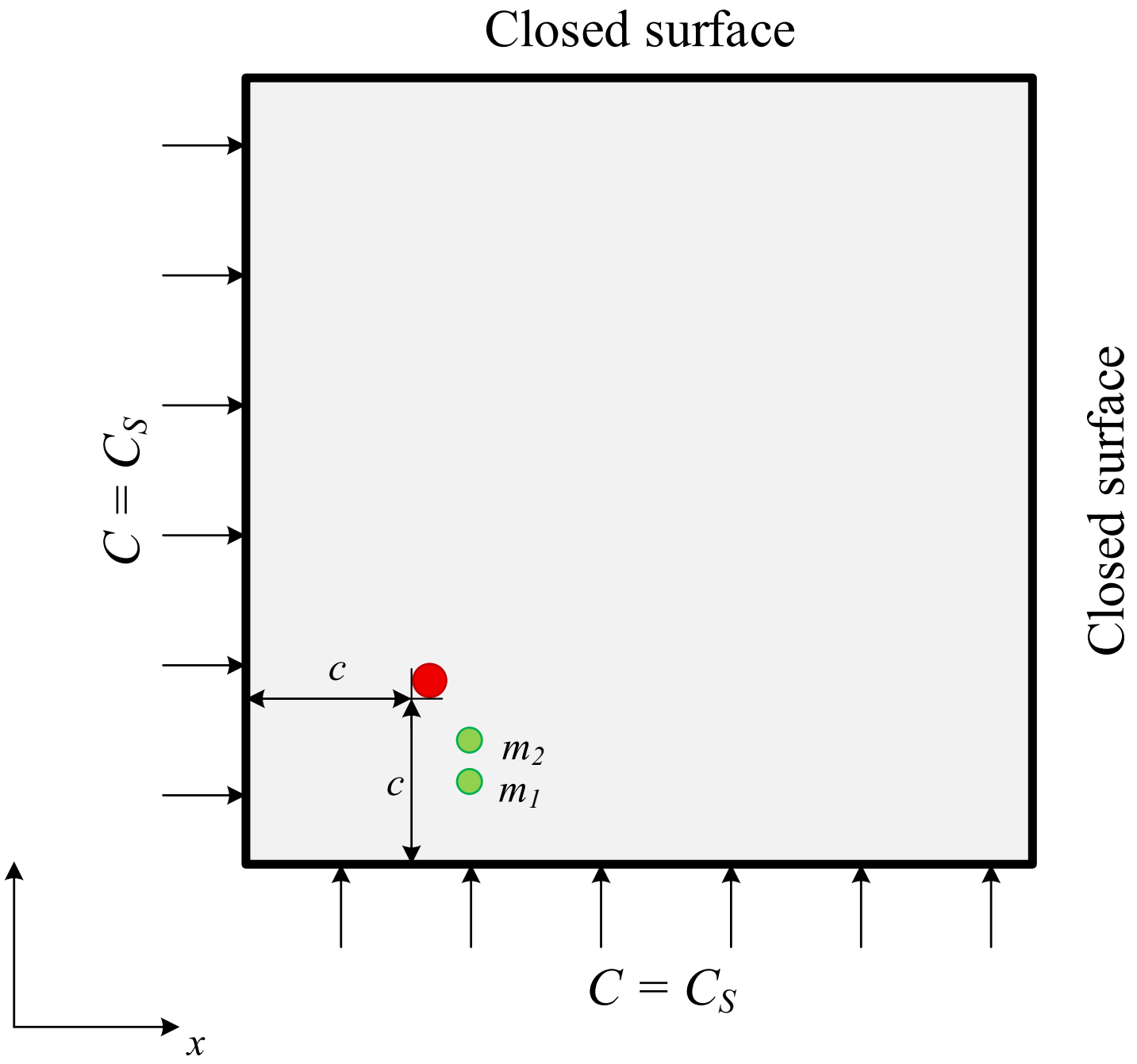

Fig. 3 Schematic of the geometry and boundary conditions for two-dimensional chloride diffusion. The two outer boundaries, $x = 0$ and $y = 0$, are exposed ($C = C_s$). The two inner boundaries, $x = 150$ and $y = 150$, are sealed surfaces ($\nabla C \cdot \boldsymbol{n} = 0$). The red circle denotes the target corner rebar (its surface at $x = y = c$), and the green circle denotes the measurement point.

The response is the logarithm of the corrosion initiation time at the corner rebar surface $(c, c)$, denoted $G = \ln t_{\mathrm{cr}}$. Measurements are two concentrations $\boldsymbol{h} = [C(\boldsymbol{x}_1, t_m), C(\boldsymbol{x}_2, t_m)]$ within the cover near the corner rebar. The measurement points are at $\boldsymbol{x}_1 = (50, 20)$ mm and $\boldsymbol{x}_2 = (50, 30)$ mm, the monitoring time is $t_m = 10$ years, and the measurement noise standard deviation is $\sigma_v = 0.01\%$. The spatial discretization uses 3-node linear triangular elements, with 5000 elements ($2 \times 50 \times 50$) and 2601 nodes ($51 \times 51$). The time integration uses the backward Euler method. The time integration interval is 0 to 200 years (physical time $t_{\max} = 200$ years), with 400 uniform time steps.

In this paper, the responses and measurement-point concentrations obtained from sample-by-sample finite element solutions are substituted into the KCQ formulas. The results thus obtained are collectively called direct KCQ. $N = 10^5$ samples are generated with a Sobol sequence, and the diffusion equation is solved sample by sample. The converged results serve as the conditional reference solution. Another $N = 10^4$ samples are used to compute direct KCQ for comparison with PCE-KCQ. The comparison examines the accuracy of the conditional statistics and the number of finite element solves. The key condition extraction rule is the same for all three. The difference is that the conditional reference solution and direct KCQ are based on sample-by-sample finite element calculations, while PCE-KCQ is based on a polynomial chaos surrogate model. PCE-KCQ uses $p = 2, 3$, and the corresponding sparse-grid integration point counts are $N_{\mathrm{SG}} = 145$ and 849, respectively. The corresponding number of finite element solves must be performed. Conditional uncertainty quantification uses RGPC to extract key conditions, with $N_{\mathrm{key}} = 1$ taken, because the first principal component has the largest $|\varrho$ with $G$.

### 6.2.2 Conditional uncertainty quantification and reliability assessment

To check the accuracy of PCE-KCQ, a set of standard normal random parameters $\boldsymbol{\theta}_{\mathrm{true}} \sim N(\boldsymbol{0}, \boldsymbol{I})$ is drawn as the true random field coefficients. It is substituted into the finite element model to obtain the true corrosion initiation time $G_{\mathrm{true}} = 2.9695$ (corresponding to $t_{\mathrm{cr}} = 19.48$ years) and the true concentrations $\boldsymbol{C}_{\mathrm{true}} = [0.4382, 0.3011]\%$ at the two measurement points. The measurement error is taken as independent Gaussian random variables with standard deviation $\sigma_v = 0.01\%$. The measured values are generated by adding artificially specified measurement errors to the true concentrations, namely $\boldsymbol{z} = [0.4432, 0.2961]\%$. The conditional reference solution, direct KCQ, and PCE-KCQ use the same set of synthetic measured values. Table 7 lists the response mean $\mu_G$, standard deviation $\sigma_G$, and reliability $R(T)$ for the unconditional result, conditional reference solution, direct KCQ ($N = 10^4$), and PCE-KCQ ($p = 2, 3$). Fig. 4 shows the corresponding probability density function and cumulative distribution function.

Table 7 Comparison of statistics from the unconditional result, conditional reference solution, direct KCQ, and PCE-KCQ (values in parentheses are errors relative to the conditional reference solution; mean errors are in the $t_{\mathrm{cr}}$ space and standard deviation errors are in the $G$ space)

| Method | $\mu_G$ | $\sigma_G$ | $R(10)$ | $R(20)$ | $R(30)$ |
| --- | --- | --- | --- | --- | --- |
| Unconditional result | 3.1864 | 0.3113 | 0.9977 | 0.7308 | 0.2452 |
| Conditional reference solution | 2.9019 | 0.0861 | $> 0.9999$ | 0.1401 | $< 10^{-4}$ |
| Direct KCQ($N = 10^4$) | $2.9039\,(+0.20\%)$ | $0.0859\,(-0.21\%)$ | $> 0.9999$ | $0.1491\,(+6.37\%)$ | $< 10^{-4}$ |
| PCE-KCQ($p = 2$) | $2.8980\,(-0.38\%)$ | $0.0782\,(-9.24\%)$ | $> 0.9999$ | $0.1120\,(-20.1\%)$ | $< 10^{-4}$ |
| PCE-KCQ($p = 3$) | $2.9026\,(+0.07\%)$ | $0.0823\,(-4.42\%)$ | $> 0.9999$ | $0.1383\,(-1.35\%)$ | $< 10^{-4}$ |

From Table 7, the relative error of the conditional mean of PCE-KCQ does not exceed $0.4\%$ for $p = 2, 3$. The relative error of the standard deviation decreases from $9.24\%$ at $p = 2$ to $4.42\%$ at $p = 3$. The relative error of $R(20)$ decreases from $20.1\%$ to $1.35\%$. This shows that increasing the order improves both the standard deviation and the reliability estimates.

For direct KCQ at $N = 10^4$, the errors of the conditional mean and standard deviation are $+0.20\%$ and $-0.21\%$, respectively, and the $R(20)$ error is $+6.37\%$. The corresponding errors of PCE-KCQ ($p = 3$) are $+0.07\%$, $-4.42\%$, and $-1.35\%$. Its number of finite element solves is 849, about $1/12$ of that of direct KCQ ($N = 10^4$). Compared with direct KCQ, PCE-KCQ ($p = 3$) has smaller errors in the mean and $R(20)$, and a slightly larger error in the standard deviation. However, it reaches conditional statistics of the same order of accuracy with fewer finite element solves.

Compared with the unconditional result, after introducing the measurement conditions, the standard deviation of $G$ decreases from 0.3113 to 0.0861, a reduction of about $72\%$. The conditional mean decreases from 3.1864 to 2.9019, which is closer to the true value 2.9695 than the unconditional result. In terms of reliability, $R(20)$ decreases from 0.731 to 0.140, and $R(30)$ decreases from 0.245 to below $10^{-4}$. Taking $R_{\text{target}} = 0.90$, the maintenance trigger time $t_{\text{maint}}$ back-calculated from the conditional cumulative distribution is about 16.3 years. This can be used to determine the time window for the next inspection or maintenance.

Fig. 4 shows the unconditional and conditional distributions of $G$. The latter includes the conditional reference solution and PCE-KCQ ($p = 2,3$). Compared with the unconditional curves, the conditional probability density curve is noticeably narrower, and the conditional cumulative distribution curve is steeper. The true value $G_{\text{true}}$ falls within the high-probability region of the conditional distribution. The curves of the conditional reference solution and PCE-KCQ essentially coincide. The deviation of $p = 3$ is less than $p = 2$, consistent with the trend in Table 7, where the relative error of the standard deviation decreases from $9.24\%$ to $4.42\%$.

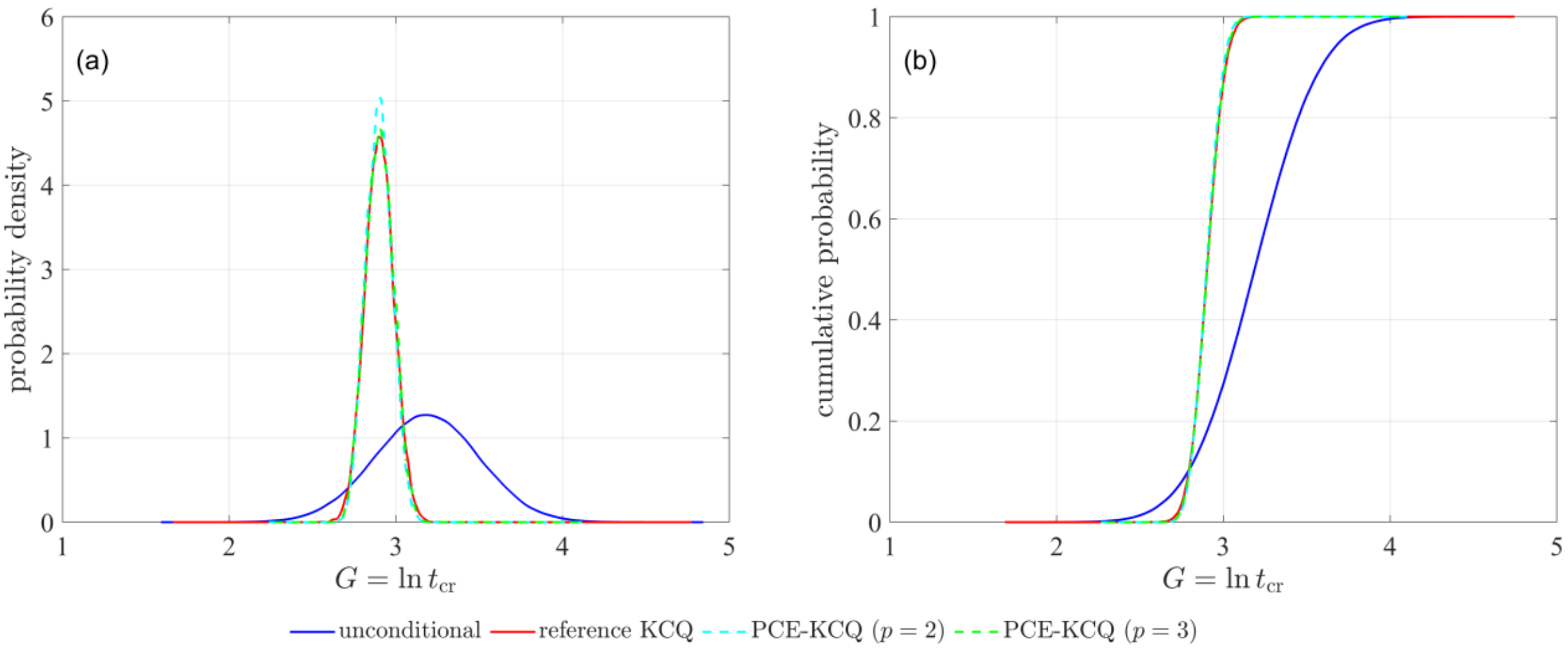

Fig. 4 Unconditional and conditional distributions of response $G = \ln t_{\text{cr}}$: (a) probability density function; (b) cumulative distribution function.

Fig. 5 shows the mean and standard deviation of the chloride concentration field from PCE-KCQ of $p = 3$ at year $t = 10, 20, 30$. In the figure, the uncertainty is mainly concentrated in the cover near the exposed surface and advances toward the rebar position over time. Fig. 6 shows the unconditional and conditional ($p = 3$) mean and $\pm$ standard deviation intervals of the concentration at the rebar and the two measurement points over time. In the figure, the conditional intervals are noticeably narrower and approach the true concentration. Together, the two sets of results show that the measurement conditions not only reduce the dispersion of the response statistics, but also reduce the uncertainty of the concentration field in space and time.

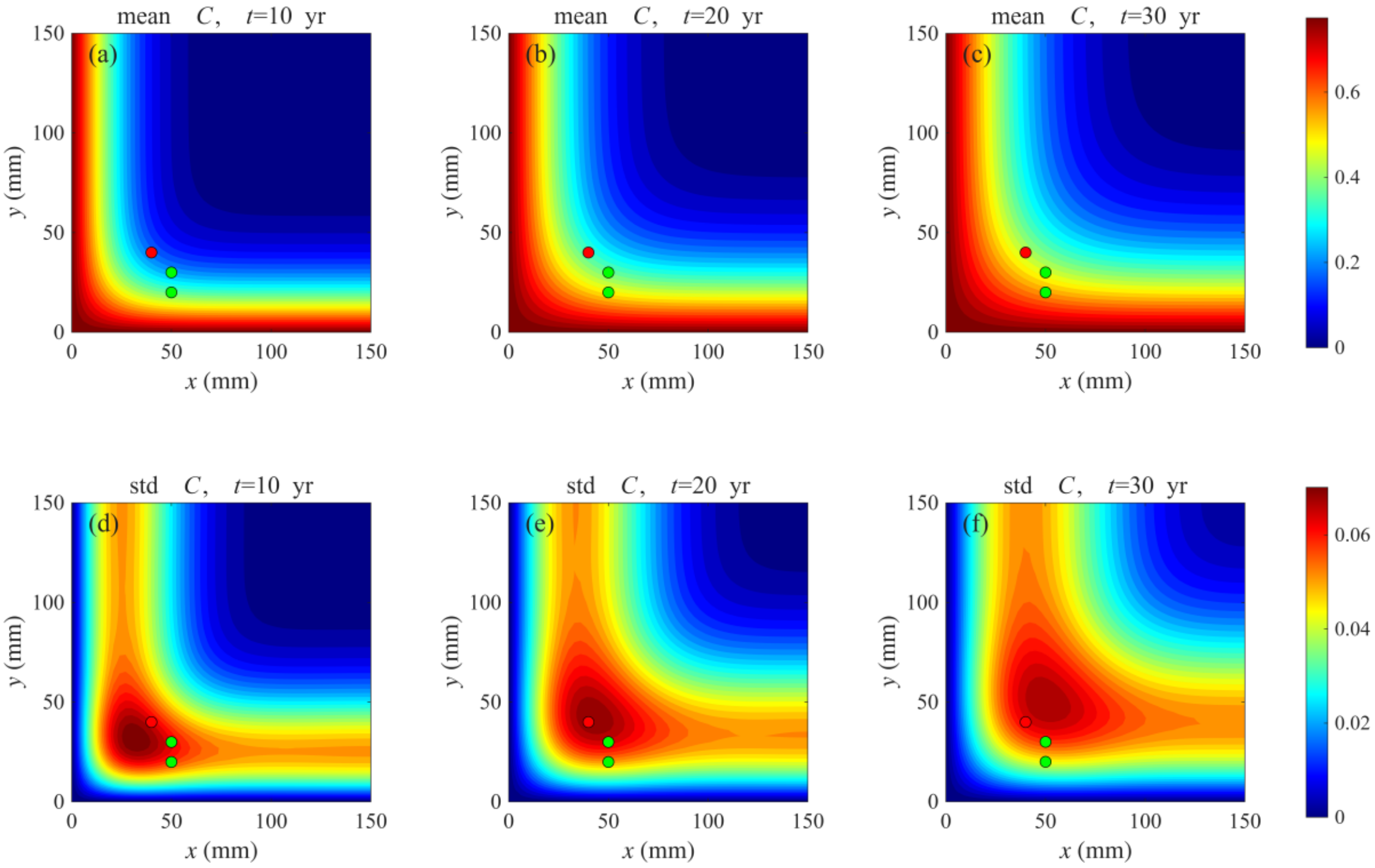

Fig. 5 Spatial distributions of the concentration field mean (top row) and standard deviation (bottom row) from the $p = 3$ field surrogate (year $t = 10, 20, 30$).

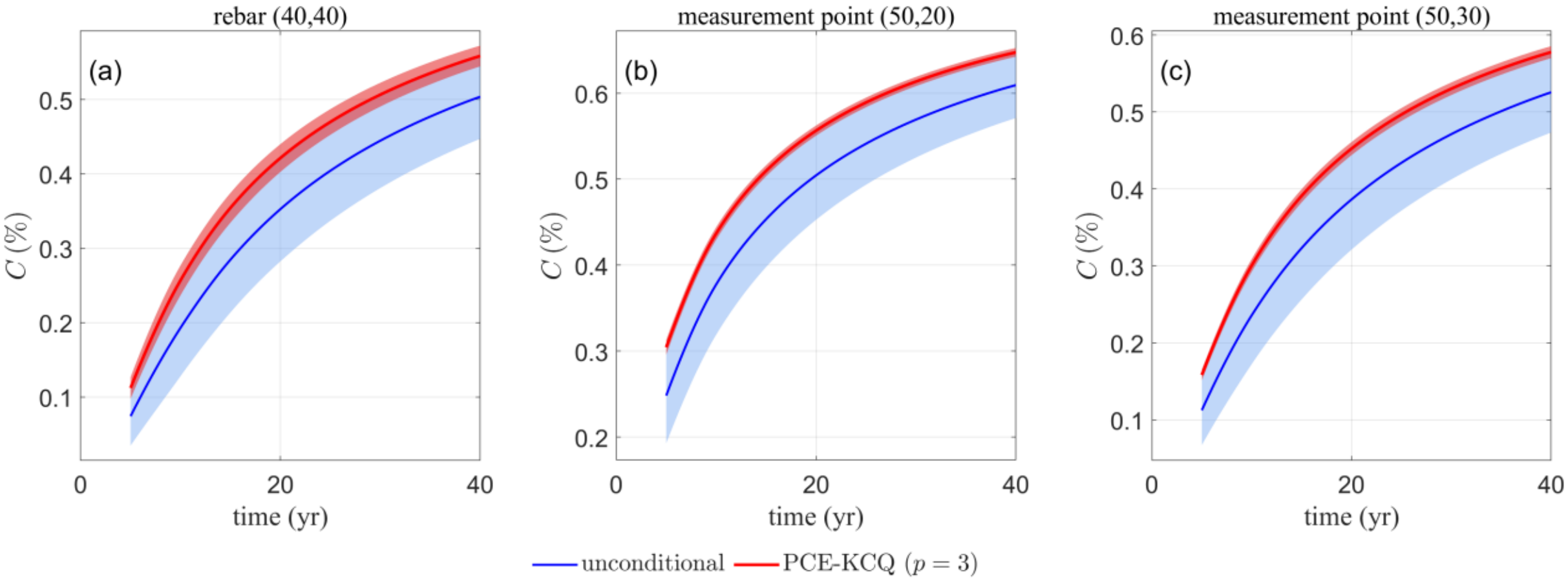

Fig. 6 Unconditional (blue band) and conditional $p = 3$ (red band) mean and $\pm$ standard deviation intervals of the concentration at the rebar and two measurement points over time.

## 6.3 Example 3: three-dimensional chloride diffusion and random field in a harbor wharf crossbeam

### 6.3.1 Problem setup

Chloride ingress in real marine engineering is usually a three-dimensional process. For the crossbeam of a high-pile wharf, the bottom and two side surfaces are exposed to the splash zone. The top surface is covered by the deck. The surface chloride concentration also accumulates year by year with exposure time. Therefore, conditional uncertainty quantification of the corrosion initiation time of such members is of direct engineering significance. This analysis should consider three-dimensional chloride diffusion and time-varying surface concentration.

This section selects a segment of a crossbeam in a high-pile wharf as the analysis object.

As shown in Fig. 7, the beam dimensions along the $x$, $y$, and $z$ directions are $L_x = 300$ mm, $L_y = 500$ mm, and $L_z = 1000$ mm, respectively. The computational domain is $[0, L_x] \times [0, L_y] \times [0, L_z]$. The bottom face ($y = 0$) and the two side faces ($x = 0$, $x = L_x$) are exposed to the chloride environment of the splash zone. The top face ($y = L_y$) is connected to the bridge deck. The front and rear end faces ($z = 0$, $z = L_z$) are treated as no-flux boundaries. A longitudinal main rebar with a diameter of 25 mm is placed at each of the four corners of the cross section. The rebar surfaces (critical concentration evaluation points) are located at $(50, 50)$, $(250, 50)$, $(50, L_y - 50)$, and $(250, L_y - 50)$ mm, respectively. The concrete cover thickness is $c = 50$ mm (to the rebar surface). The spatial discretization uses 4-node linear tetrahedral elements, with 112500 elements and 21216 nodes. The time integration uses the backward Euler method. The time integration interval is 0 to 200 years (physical time $t \in [0, 200]$ years), with 400 uniform time steps.

The surface chloride concentration accumulates year by year with exposure time. A linear accumulation-saturation model is adopted[53]

$$C_s(t) = C_{s,\max} \frac{t}{t + t_c}, \tag{68}$$

where $C_{s,\max}$ is the stable value of the surface concentration (a random variable), and $t_c = 10$ years is the cumulative characteristic time. The time-dependent surface concentration slows chloride ingress at early times, delaying the corrosion initiation time relative to the constant surface concentration case.

The reference-age diffusion coefficient $D_0(\boldsymbol{x})$ is modeled as a three-dimensional lognormal random field. That is, $Y(\boldsymbol{x}) = \ln D_0(\boldsymbol{x})$ is a Gaussian field with mean $\mu_{\ln D_0}$ and standard deviation $\sigma_{\ln D_0}$. Its covariance function is of separable Gaussian type

$$C_Y(\boldsymbol{x}, \boldsymbol{x}') = \sigma_{\ln D_0}^2 \exp\left[ -\frac{(x - x')^2}{l_x^2} - \frac{(y - y')^2}{l_y^2} - \frac{(z - z')^2}{l_z^2} \right], \tag{69}$$

where $l_x = l_y = l_z = 600$ mm. The K-L expansion of the three-dimensional random field is the same as in Example 2. Only $(x, y)$ in the two-dimensional covariance kernel is extended to $(x, y, z)$. By the same variance ratio criterion $\sum_{k=1}^{M} \eta_k / \sum_k \eta_k \geq 95\%$, $M = 5$ is determined. Taking $\mathrm{CV}_{D_0} = 0.2$, $\sigma_{\ln D_0} \approx 0.198$ is obtained from the same relation. In addition to the $D_0$ three-dimensional random field, the stable surface concentration $C_{s,\max}$ is also treated as a random variable to reflect the variation of the surface concentration in the splash zone. The remaining parameters are fixed. The total number of random variables is $d = M + 1 = 6$. The main calculation parameters are listed in Table 8.

Table 8 Parameter settings for the three-dimensional harbor wharf cross-beam example

| Parameter | Symbol | Value |
| --- | --- | --- |
| Section width | $L_x$ | 300 mm |
| Section height | $L_y$ | 500 mm |
| Beam segment length | $L_z$ | 1000 mm |
| Concrete cover thickness (to rebar surface) | $c$ | 50 mm |
| Surface positions of the two bottom corner rebars (x,y) | — | $(50,50)$, $(250,50)$ mm |
| Critical chloride concentration | $C_{\mathrm{cr}}$ | 0.4% (cementitious materials) |
| Age factor | $n$ | 0.15(fixed) |
| Reference age | $t_0$ | 28 days |
| Mean stabilized surface concentration | $\mu_{C_{s,\max}}$ | 0.8% (cementitious materials) |
| Coefficient of variation of surface concentration | $\mathrm{CV}_{C_{s,\max}}$ | 0.2 |
| Cumulative characteristic time of surface concentration | $t_c$ | 10 years(constant) |
| Mean diffusion coefficient | $\mu_{D_0}$ | $2 \times 10^{-12}$ $\mathrm{m}^2/\mathrm{s}$ |
| Coefficient of variation of diffusion coefficient | $\mathrm{CV}_{D_0}$ | 0.2 |
| Correlation length | $l_x = l_y = l_z$ | 600 mm |
| K-L truncation order | $M$ | 5 (variance ratio 95.08%) |
| Measurement times | $t_{m1}, t_{m2}$ | 10 years, 20 years |
| Number of measurement points | $n_{\mathrm{m}}$ | 12(2 times $\times$ 3 holes $\times$ 2 layers) |
| Measurement point layout | — | Vertical drilling from the bottom surface; depths 15 and 30 mm |
| Measurement error distribution | — | Student-*t*($\nu = 3$) |
| Marginal standard deviation of measurement error | $\sigma_v$ | 0.01% (concentration) |
| Error correlation coefficient | $\rho$ | 0.6 for the same borehole, 0.3 for different boreholes |

For any cross section, the time at which the chloride concentration at the surface of the bottom corner rebar reaches the critical value is defined as the corrosion initiation time $t_{\mathrm{cr}}$ of that section. The two bottom main rebars are close to both the bottom face and the adjacent side face, which are two exposed faces, so their corrosion initiation time is earlier. The two top rebars are exposed on one face only, so their corrosion initiation time is delayed. Therefore, the corrosion initiation reliability of this beam segment mainly considers the two bottom rebars.

The chloride ingress condition is the same along the beam length. However, the spatial variability of the random field of the diffusion coefficient causes differences in corrosion initiation time among sections. The earliest corrosion initiation time among all sections along the beam length is taken as the response, denoted as $T_{\mathrm{cr,min}} = \min_{i,z} t_{\mathrm{cr}}^{(i,z)}$ (years), where $i$ denotes the two bottom corner bars, and $z$ denotes the section position along the beam length. This response reflects the earliest corrosion risk of the whole beam. In the calculation, 11 equally spaced sections are taken along the beam length ($z = 0, 0.1, \ldots, 1.0$ m). For the two bottom corner bars $(50, 50, z)$ and $(250, 50, z)$, $t_{\mathrm{cr}}$ is solved separately. This gives 22 points in total, and the minimum is taken to obtain $T_{\mathrm{cr,min}}$.

Measurements are taken at 12 concentration points within the concrete cover and near the bottom corner rebars. They correspond to two inspections ($t_{m1} = 10$ years and $t_{m2} = 20$ years). At year 10, 3 boreholes ($z = 200, 500, 800$ mm) are drilled along the beam length on the left rebar ($x = 50$ mm). At year 20, 3 boreholes ($z = 350, 650, 950$ mm, staggered from those at year 10) are drilled along the beam length on the right rebar ($x = 250$ mm). Each borehole is sampled vertically from the bottom at 2 depths (15 and 30 mm). These depths are within the concrete cover and do not reach the rebar surface. There are 12 measurement points in total. The measurement error follows a multivariate Student-$t$ distribution with $\nu = 3$ degrees of freedom. This distribution describes possible large errors in inspection. It has zero mean and marginal standard deviation $\sigma_v = 0.01\%$ [13]. For Student-$t$ errors, the key condition noise $\boldsymbol{Pv}$ still follows a Student-$t$ distribution. Its degrees of freedom are the same as those of $\boldsymbol{v}$. The KCQ weights are computed from the corresponding multivariate $t$ density. Measurement errors are correlated among points. The correlation coefficient is $\rho = 0.6$ for the 2 layers in the same borehole and $\rho = 0.3$ for different boreholes. This correlation arises from sampling from the same borehole and from the same operator. The measurement point numbers, coordinates, and layout are listed in Table 9 and Fig. 7(c), respectively.

Table 9 Measurement point numbering, coordinates, and measurement times ($C_{2k-1}$ is the shallow layer at 15 mm, $C_{2k}$ is the deep layer at 30 mm)

| Borehole | $x$ (mm) | $z$ (mm) | Measurement time | Shallow point | Deep point |
| --- | --- | --- | --- | --- | --- |
| 1 | 50 | 200 | 10 years | $C_1$ | $C_2$ |
| 2 | 50 | 500 | 10 years | $C_3$ | $C_4$ |
| 3 | 50 | 800 | 10 years | $C_5$ | $C_6$ |
| 4 | 250 | 350 | 20 years | $C_7$ | $C_8$ |
| 5 | 250 | 650 | 20 years | $C_9$ | $C_{10}$ |
| 6 | 250 | 950 | 20 years | $C_{11}$ | $C_{12}$ |

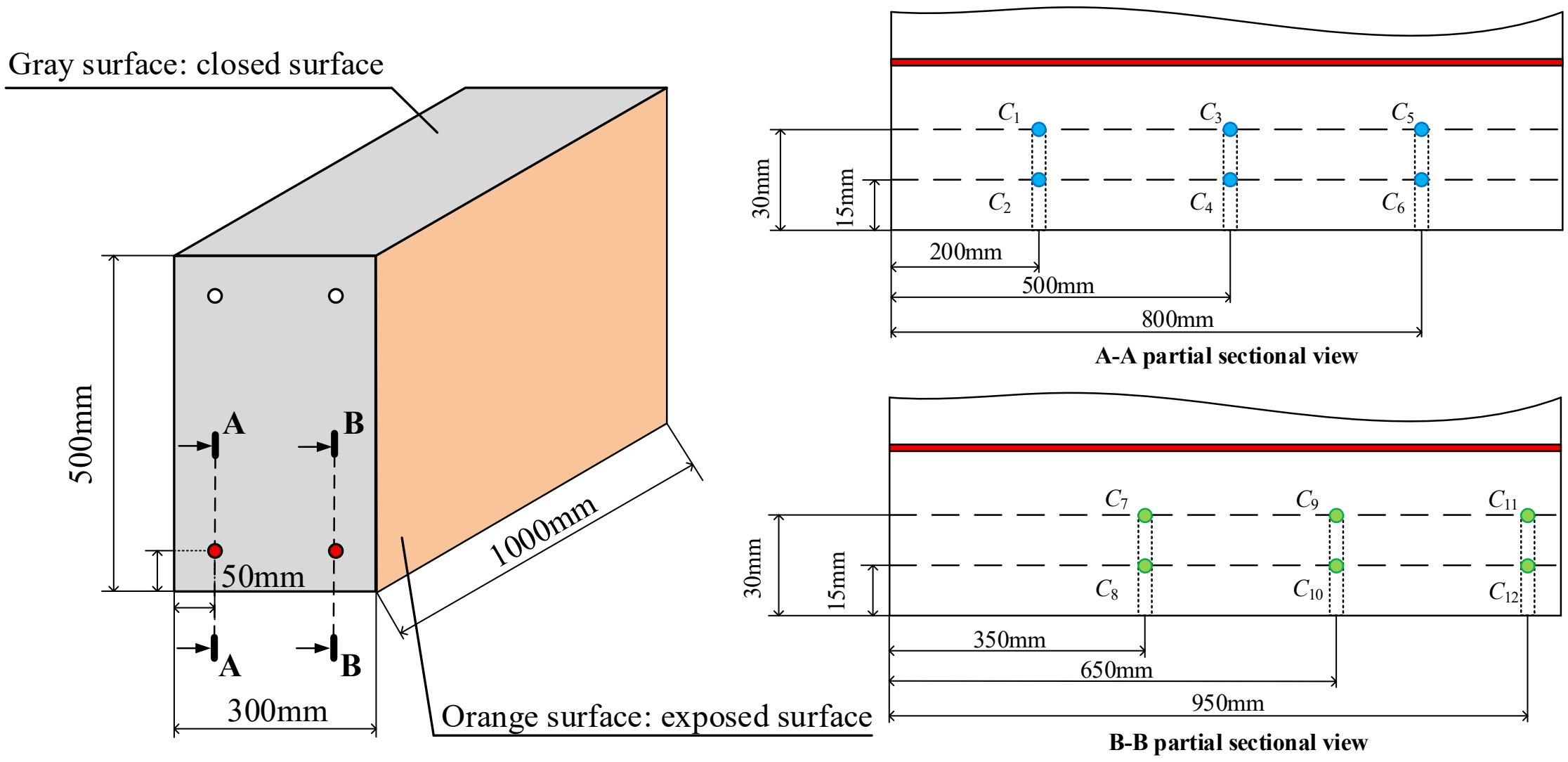

(a) 3D schematic diagram

(b) Partial sectional views at the measuring points

Fig. 7 Geometry, reinforcement, and measurement point layout of the harbor wharf crossbeam. (a) Three-dimensional beam schematic: orange denotes exposed surfaces (bottom face $y=0$ and two side faces $x=0$, $x=L_x$, $C=C_s(t)$), and gray denotes no-flux surfaces (top face $y=L_y$ and both end faces). The front section shows four longitudinal main bars: red solid circles denote the two controlling bars, and white hollow circles denote the two non-controlling bars. $x$, $y$, and $z$ denote the coordinate directions. (b) Cross-section $x$ to $y$: $c=50$ mm is the concrete cover thickness (to the bar surface), and blue arrows show the chloride ingress direction. (c) Bottom view $z$ to $x$: 6 drilled holes, 2 layers per hole, and 12 measurement points $C_1$ to $C_{12}$ in total. Blue denotes the left drilled holes at 10 years ($x=50$ mm), and green denotes the right drilled holes at 20 years ($x=250$ mm). Red solid lines mark the main bar positions at $x=50$ and 250 mm.

To examine the conditional uncertainty quantification performance of PCE-KCQ, this example considers three aspects. These are the comparison between unconditional and conditional results, the effect of the number of key conditions $N_{\text{key}}=1,3,5$ on conditional statistics, and the accuracy of PCE-KCQ relative to the conditional reference solution. A set of parameters $\boldsymbol{\xi}_{\text{true}}$ is drawn as the true parameters. Three-dimensional finite element analysis gives the true chloride concentration distribution at the measurement points and the true earliest corrosion initiation time $T_{\text{cr,min}}(\boldsymbol{\xi}_{\text{true}})=60.89$ years. The measured values are generated by adding random measurement errors to the true concentrations at the 12 points. The errors follow a Student-*t* distribution. The conditional reference solution is obtained by sample-by-sample finite element solutions. In this example, PCE-KCQ replaces sample-by-sample finite element solutions with a PCE surrogate, with $p=5$. The PCE coefficients are determined by least squares[22,42]. The sampling points are $N_{\text{s}}=1000$ Sobol points. The conditional uncertainty quantification still uses RGPC to select the number of key conditions $N_{\text{key}}=1,3,5$.

### 6.3.2 Conditional uncertainty quantification and reliability assessment

Table 10 summarizes the results of the unconditional result, the conditional reference solution, the direct KCQ, and the PCE-KCQ. These include the mean and standard deviation of the response $T_{\mathrm{cr,min}}$ and the corrosion initiation reliability at 50, 60, and 70 years. The conditional reference solution is the KCQ result obtained by solving the finite element model sample by sample with $N=10^5$ samples. It serves as the accuracy reference. The direct KCQ uses no surrogate and is still computed by sample-by-sample finite element analysis. Two sample levels, $N=1000$ and $N=5000$, are listed in the table. The former uses the same number of samples as the PCE-KCQ surrogate construction. The latter serves as a high-sample-size control, used to judge whether PCE-KCQ can achieve similar accuracy with fewer finite element solves. The PCE-KCQ replaces sample-by-sample finite element analysis with a PCE surrogate. Its conditional statistics are computed from $10^5$ PCE evaluation samples. The values in parentheses are the errors of the mean, the standard deviation, and $R(60)$ relative to the conditional reference solution. Fig. 8 shows the probability density functions and cumulative distribution functions obtained by the different methods.

Table 10 Comparison of the unconditional result and the conditional uncertainty quantification results for the response $T_{\mathrm{cr,min}}$ (years) (values in parentheses are the errors of the mean, the standard deviation, and $R(60)$ relative to the conditional reference solution)

| Method | $N_{\mathrm{key}}$ | $\mu$ (years) | $\sigma$ (years) | $R(50)$ | $R(60)$ | $R(70)$ |
| --- | --- | --- | --- | --- | --- | --- |
| Unconditional result | - | 75.45 | 31.74 | 0.829 | 0.638 | 0.458 |
| Conditional reference solution | 1 | 61.25 | 4.23 | 0.993 | 0.641 | 0.015 |
| Direct KCQ($N=1000$) | 1 | 61.87 (+1.00%) | 4.11 (−2.91%) | 0.998 | 0.734 (+14.46%) | 0.013 |
| Direct KCQ($N=5000$) | 1 | 61.29 (+0.06%) | 4.13 (−2.42%) | 0.996 | 0.650 (+1.36%) | 0.017 |
| PCE-KCQ($N_{\mathrm{s}}=1000$) | 1 | 61.40 (+0.23%) | 4.30 (+1.71%) | 0.992 | 0.659 (+2.83%) | 0.015 |
| Conditional reference solution | 3 | 61.00 | 3.84 | 0.993 | 0.633 | 0.005 |
| Direct KCQ($N=1000$) | 3 | 61.65 (+1.06%) | 3.82 (−0.41%) | $>0.999$ | 0.732 (+15.48%) | 0.003 |
| Direct KCQ($N=5000$) | 3 | 61.03 (+0.05%) | 3.69 (−3.83%) | 0.998 | 0.639 (+0.92%) | 0.006 |
| PCE-KCQ($N_{\mathrm{s}}=1000$) | 3 | 61.15 (+0.25%) | 3.93 (+2.59%) | 0.993 | 0.653 (+3.03%) | 0.005 |
| Conditional reference solution | 5 | 61.12 | 3.38 | 0.997 | 0.659 | 0.002 |
| Direct KCQ($N=1000$) | 5 | 62.73 (+2.63%) | 3.05 (−9.84%) | $>0.999$ | 0.840 (+27.42%) | 0.003 |
| Direct KCQ($N=5000$) | 5 | 60.94 (−0.31%) | 3.74 (+10.82%) | $>0.999$ | 0.644 (−2.37%) | 0.002 |
| PCE-KCQ($N_{\mathrm{s}}=1000$) | 5 | 61.56 (+0.72%) | 3.47 (+2.79%) | 0.998 | 0.713 (+8.17%) | 0.002 |

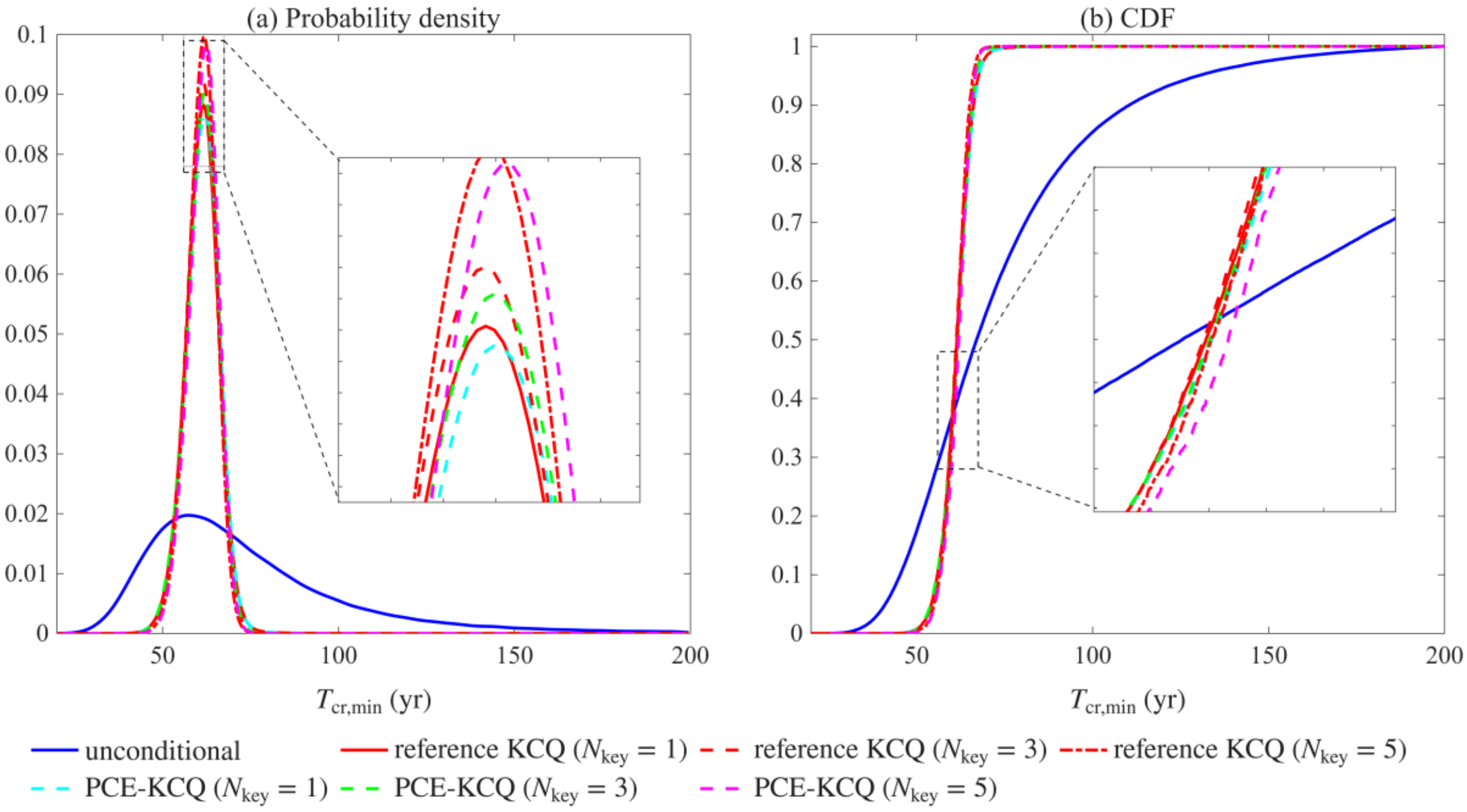

Fig. 8 Unconditional and conditional distributions of the response $T_{cr,min}$ (years) ($N = 10^5$): (a) probability density function; (b) cumulative distribution function. Unconditional result (blue solid line), conditional reference solutions ($N_{key} = 1,3,5$, shown as red solid, dashed, and dash-dotted lines), and PCE-KCQ ($p = 5$, $N_{key} = 1,3,5$, shown as cyan, green, and magenta dashed lines). The insets in (a) and (b) are local enlargements near the distribution peak and near $T = 60$ years, respectively.

Table 10 shows that, for PCE-KCQ ($p = 5$), the maximum relative error of the conditional mean among the three $N_{key} = 1,3,5$ groups is $0.72\%$. The maximum absolute relative error of the conditional standard deviation is $2.79\%$. These results indicate that PCE-KCQ reproduces the mean and standard deviation of the conditional reference solution well. In the conditional probability density and conditional cumulative distribution shown in Fig. 8, the PCE-KCQ curves essentially coincide with those of the conditional reference solution.

To further show that PCE-KCQ can approach the accuracy of high-sample-size direct KCQ with fewer finite element solves, Table 10 also lists direct KCQ results with $N = 1000$ and $N = 5000$ samples for comparison. At $N = 1000$, direct KCQ uses the same number of finite element solves as PCE-KCQ needs to build the surrogate. However, its relative error of $R(60)$ is $14\% \sim 27\%$, and its maximum standard deviation error is $9.84\%$. These errors are insufficient for stable evaluation of the conditional reliability. After the sample number increases to $N = 5000$, the errors of the mean and of $R(60)$ for direct KCQ fall below $0.31\%$ and $2.37\%$, respectively. The standard deviation error still reaches $10.82\%$ at $N_{key} = 5$. The absolute deviation of $R(70)$ from the reference solution is still $0.001 \sim 0.002$ at $N_{key} = 1,3$. The PCE-KCQ surrogate requires only $N_s = 1000$ Sobol points. Its number of finite element solves is about $1/5$ of that of direct KCQ at $N = 5000$. The maximum errors of the conditional mean, the standard deviation, and $R(60)$ are $0.72\%$, $2.79\%$, and $8.17\%$, respectively. These are of the same accuracy order as direct KCQ with $N = 5000$ samples. The standard deviation and tail reliability are better, while the errors of the mean and of $R(60)$ are slightly larger.

The above comparison concerns a single measurement. Suppose the same component yields $K$ groups of measurement values at different inspection times. Each group then requires a separate conditional evaluation. When direct KCQ takes $N$ samples per group, it must perform $N$ finite element solves again for each group. For $K$ groups, the total is $K \times N$ solves. The offline surrogate of PCE-KCQ is built only once. Under an unchanged measurement layout, the $K$ groups share the same surrogate. The total number of finite element solves remains $N_{\mathrm{s}}$, or $N_{\mathrm{s}} / K$ on average per group. Therefore, as the number of measurement groups increases, the average finite element cost of PCE-KCQ decreases, and its efficiency advantage becomes more pronounced.

Compared with the unconditional result, at $N_{\mathrm{key}} = 1$ the standard deviation of the conditional reference solution drops from 31.74 years to 4.23 years. Its mean drops from 75.45 years to 61.25 years, so the conditional mean is closer to the true value of 60.89 years. The PCE-KCQ conditional mean is 61.40 years and the standard deviation is 4.30 years, close to the conditional reference solution. After measurement conditions are introduced, $R(50)$ increases from 0.829 to 0.993, and $R(70)$ decreases from 0.458 to 0.015. This shows that the measurement information mainly reduces the probability of long-life cases. In Fig. 8, the peak of the conditional probability density curve is higher than that of the unconditional curve. The conditional cumulative distribution curve is steeper, consistent with the reduction in standard deviation. From the cumulative distribution curves in Fig. 8, at $R_{\mathrm{target}} = 0.90$ the life corresponding to a reliability of 0.90 lies between 50 and 60 years. Compared with the unconditional uncertainty quantification result, this conditional life estimate provides a more precise basis for choosing inspection and maintenance times.

For the concentration field at the mid-span section $x = 140$ mm of the crossbeam, the PCE surrogate of $p = 5$ is also built by least squares ($N_{\mathrm{s}} = 1000$). Figs. 9 and 10 show the conditional mean field and the conditional standard deviation field of the chloride concentration at the mid-span section $x = 140$ mm computed by PCE-KCQ ($N_{\mathrm{key}} = 1, 3, 5$, $t = 30, 50, 70$ years). In the figures, the conditional mean decreases from the bottom face $y = 0$ toward the beam interior and increases with time. At 70 years, the concentration near the bottom face has increased markedly. The conditional standard deviation is larger near the ingress front. This indicates that this region is more sensitive to the random field variability. Thus PCE-KCQ provides the $T_{\mathrm{cr,min}}$ conditional statistics and also the spatial distribution of the conditional concentration field.

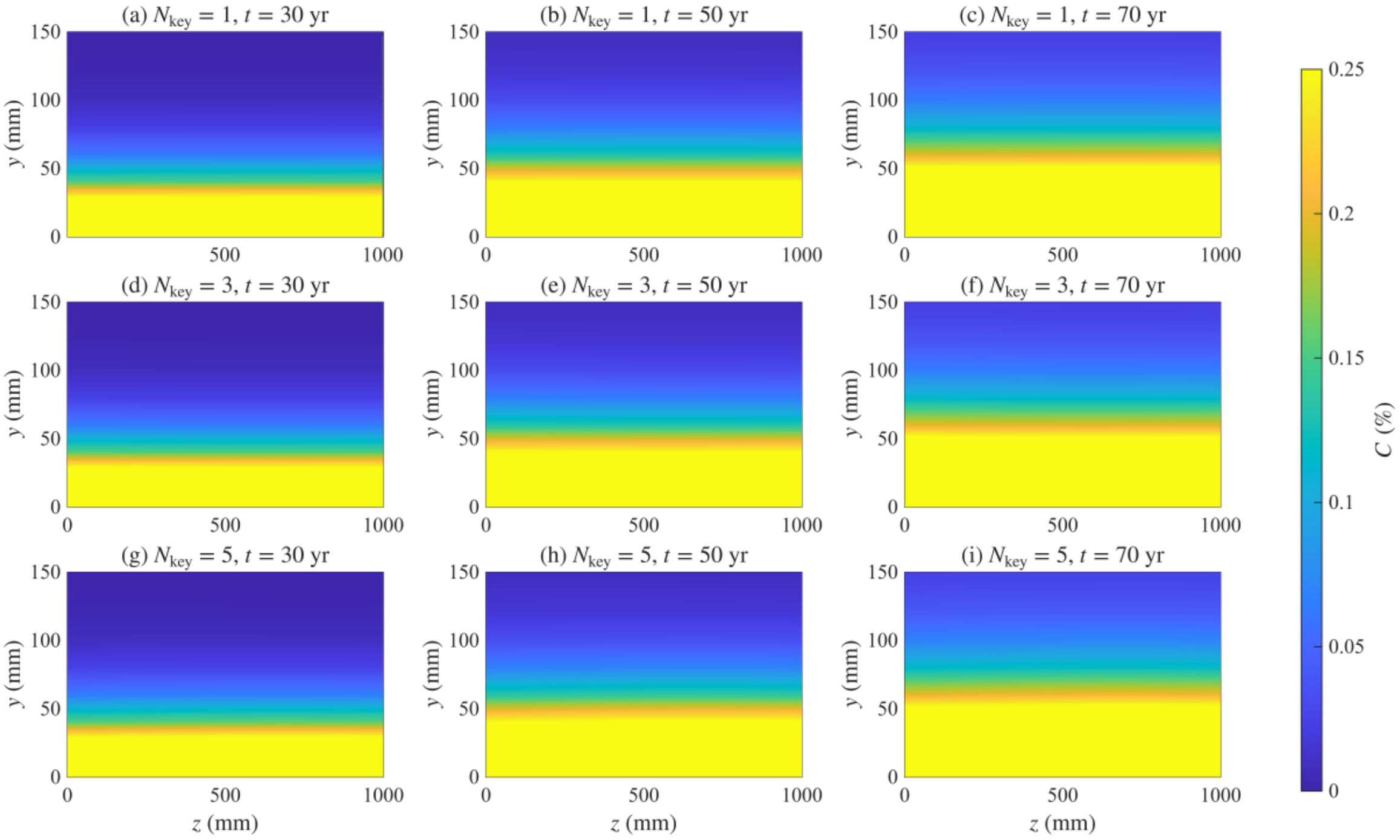

Fig. 9 Conditional mean of the concentration field at the mid-span section $x = 140$ mm of the crossbeam computed by PCE-KCQ: the three rows are $N_{key} = 1,3,5$, and the three columns are $t = 30,50,70$ years.

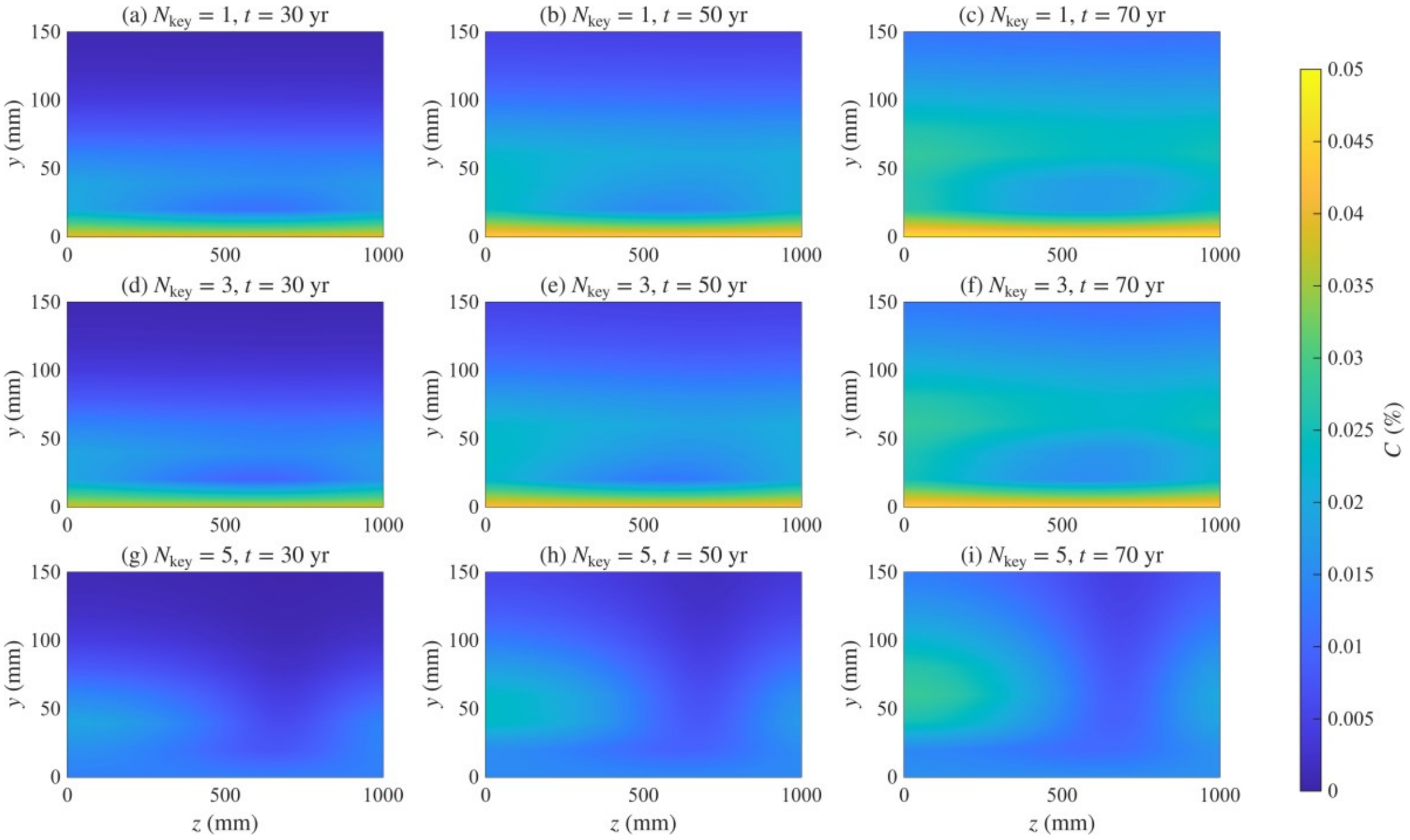

Fig. 10 Conditional standard deviation of the concentration field at the mid-span section $x = 140$ mm of the crossbeam computed by PCE-KCQ: the three rows are $N_{key} = 1,3,5$, and the three columns are $t = 30,50,70$ years.

### 6.3.3 Selection of key conditions and effective sample size

This section examines the selection of key conditions and its influence on the conditional statistics and reliability evaluation. Key conditions are selected based on the correlation coefficient $\varrho$ between each principal component and the response $T_{\mathrm{cr,min}}$ (Eq. (38)). Fig. 11(a) shows the absolute correlation coefficients $|\varrho$ between the principal components of the 12 measurement data and the response in descending order. The first principal component has $|\varrho$ [illegible]3, while $|\varrho$ for the remaining principal components does not exceed 0.084. This indicates that the first principal component captures almost all information in the measurements relevant to the response. Table 10 also shows that when $N_{\mathrm{key}}$ increases from 1 to 5, the conditional mean remains near 61 years. The conditional standard deviation decreases from 4.23 years to 3.84 and 3.38 years. $R(50)$ increases from 0.993 to 0.997. $R(60)$ varies over $0.63 \sim 0.66$. Fig. 8 also shows that when $N_{\mathrm{key}}$ increases from 1 to 5, the three conditional probability density curves and conditional cumulative distribution curves computed by PCE-KCQ essentially coincide. Therefore, further increasing the key conditions yields limited accuracy gain for the conditional statistics of the response.

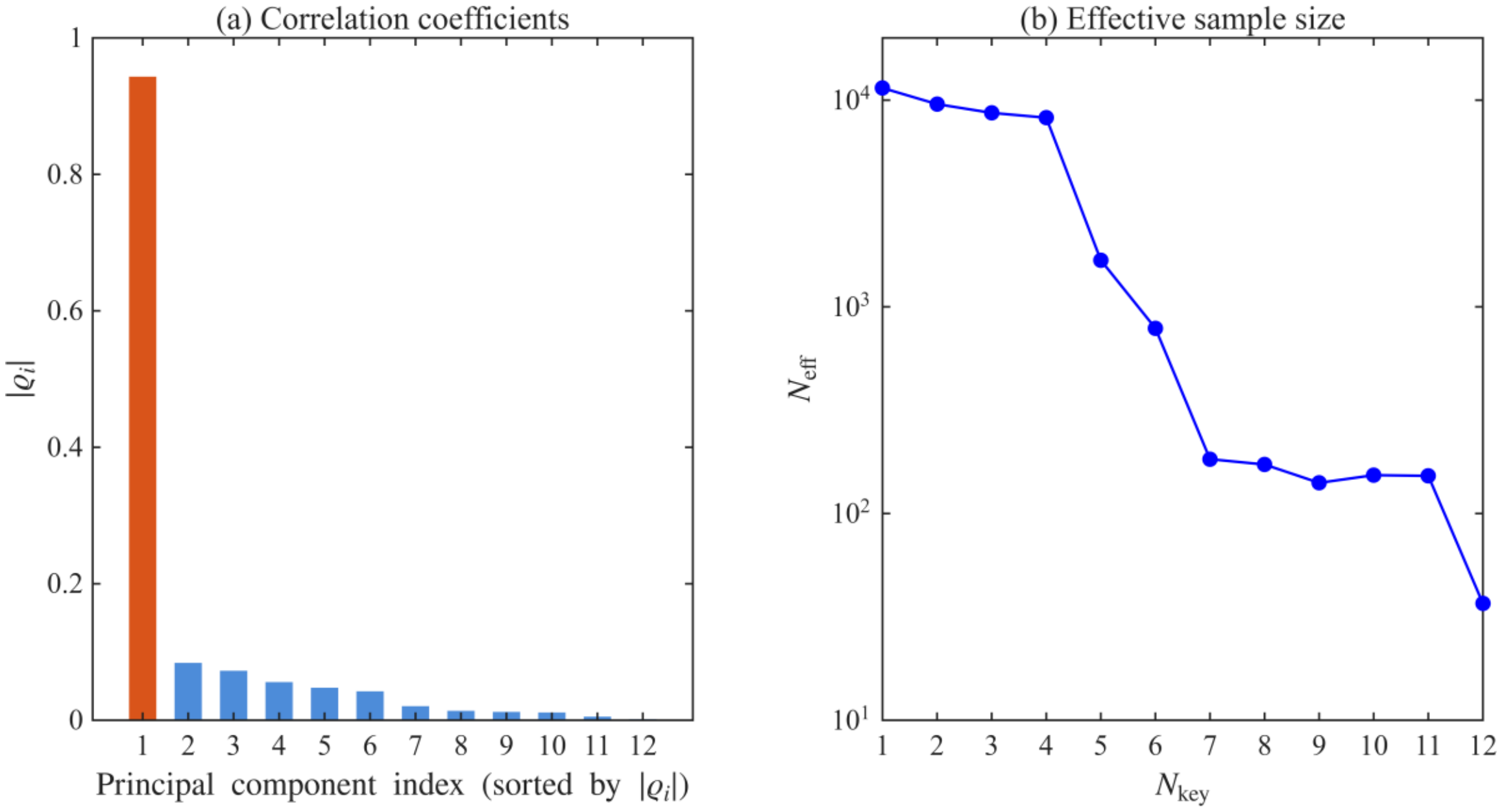

Fig. 11 Selection of key conditions and the effective sample size: (a) descending order of the absolute correlation coefficients $|\varrho$ between the 12 principal components and the response $T_{\mathrm{cr,min}}$; (b) variation of the effective sample size $N_{\mathrm{eff}}$ with the number of key conditions $N_{\mathrm{key}}$

Fig. 11(b) shows the influence of the number of key conditions $N_{\mathrm{key}}$ on the effective sample size $N_{\mathrm{eff}}$. $N_{\mathrm{eff}}$ decreases from $1.14 \times 10^4$ at $N_{\mathrm{key}} = 1$ to $2.12 \times 10^3$, $1.68 \times 10^3$ at $N_{\mathrm{key}} = 3$, $5$, and only 37 at $N_{\mathrm{key}} = 12$. The effective sample size $N_{\mathrm{eff}}$ must be sufficiently large to ensure accurate estimation of the conditional statistics of the stochastic response. Therefore, under a limited sample size, arbitrarily increasing the number of key conditions $N_{\mathrm{key}}$ also increases the error of the conditional statistics of the response. Table 10 shows that when $N_{\mathrm{key}}$ increases from 1 to 5, the relative errors of the conditional mean, the conditional standard deviation, and $R(60)$ computed by PCE-KCQ all gradually increase.

Based on the above analysis, $N_{\text{key}}$ is recommended to be $1 \sim 3$ for the conditional uncertainty quantification analysis in this example. The first principal component already captures the main information in the measurements about the response. Taking $N_{\text{key}} = 1$ already allows fairly accurate evaluation of the conditional reliability. This provides a quantitative basis for choosing inspection and maintenance times in engineering practice.

### 6.3.4 Inspection and maintenance decision analysis

To convert the conditional reliability into inspection and maintenance decisions, the target reliability is set to $R_{\text{target}}$. The time when the conditional reliability first drops to this value is defined as the maintenance trigger time $t_{\text{maint}}$, as shown in Eq. (27). This paper uses $R_{\text{target}} = 0.90$ (equivalent reliability index about 1.28) as an illustrative maintenance threshold. Results for 0.95 and 0.80 are also given, to analyze the sensitivity of the maintenance trigger time $t_{\text{maint}}$ to the target reliability $R_{\text{target}}$. Table 11 gives the maintenance trigger times of Example 3 under different target reliabilities. The focus is the decision value of the results with measurement conditions relative to the unconditional results. Table 11 shows that at $R_{\text{target}} = 0.90$, the unconditional result corresponds to about 45.45 years. The conditional reference solution is 55.95 years, and the PCE-KCQ result is 55.84 years (less than 0.2 years from the reference solution). The introduction of measurement information delays the maintenance trigger time by about 10.50 years. When $N_{\text{key}} = 3$ and 5 are taken, the conditional maintenance trigger times are 55.91 and 56.63 years, respectively. The change is less than 0.7 years, so the maintenance decision is insensitive to the number of key conditions. These results are therefore not listed in the table. When $R_{\text{target}}$ increases from 0.80 to 0.95, the conditional maintenance trigger time decreases from 58 years to 54 years, a reduction of about 4 years. The unconditional maintenance trigger time decreases by nearly 10 years. This shows that introducing measurement conditions greatly reduces the sensitivity of the maintenance trigger time to $R_{\text{target}}$.

Table 11 Maintenance trigger times computed by different methods (years)

| Method | $N_{\text{key}}$ | $R = 0.95$ | $R = 0.90$ | $R = 0.80$ |
| --- | --- | --- | --- | --- |
| Unconditional | -- | 41.17 | 45.45 | 51.58 |
| Conditional reference solution | 1 | 54.19 | 55.95 | 58.00 |
| PCE-KCQ | 1 | 54.01 | 55.84 | 58.08 |

Table 12 further compares the maintenance trigger times when only 6 points are measured at 10 years (C1-C6), when only 6 points are measured at 20 years (C7-C12), and when the two measurement sets are combined. This illustrates how measurement information at multiple times progressively updates the maintenance decision. Table 12 shows that when measuring only at year 10, the maintenance trigger time is 57.27 years. When measuring only at year 20, it is 55.09 years. With both sets combined, it is 55.95 years, about 1.3 years earlier than with the 10-year data only. All three schemes are markedly later than the unconditional result (45.45 years). From the viewpoint of inspection cost, given that the unconditional maintenance trigger time is 45.45 years, the scheme measuring 6 points only at year 20 has lower cost.

Table 12 Maintenance trigger times under multi-time inspection information ($R_{\text{target}} = 0.90$)

| Measurement information | $t_{\text{maint}}$ (years) | Relative to unconditional $\Delta t$ (years) |
| --- | --- | --- |
| Only 6 points at year 10 | 57.27 | 11.82 |
| Only 6 points at year 20 | 55.09 | 9.64 |
| Combined year 10 + year 20 | 55.84 | 10.39 |

Suppose preventive maintenance is scheduled at time $t$. If corrosion initiation has occurred before $t$, corrective maintenance is performed at the corrosion initiation time. The two cases are mutually exclusive. Then the single discounted expected cost for maintenance time $t$ is

$$V(t) = V_{\text{f}} \int_0^t \exp(-r\tau) \rho_{t_{\text{cr}}|\boldsymbol{z}}(\tau) \text{d}\tau + V_{\text{m}} \exp(-rt) \left[ 1 - p_{t_{\text{cr}}|\boldsymbol{z}}(t) \right] + V_{\text{i}}, \tag{70}$$

in which, $V_{\text{m}}$ is the preventive maintenance cost, $V_{\text{f}}$ is the corrective maintenance cost after corrosion initiation, $V_{\text{i}}$ is the measurement cost, and $r = 0.02$ is the annual discount rate. $\rho_{t_{\text{cr}}|\boldsymbol{z}}(\cdot)$ and $p_{t_{\text{cr}}|\boldsymbol{z}}$ are the conditional probability density and conditional cumulative distribution function of the corrosion initiation time, respectively. When measurement is not considered, $V_{\text{i}}$ can be omitted. $\rho_{t_{\text{cr}}|\boldsymbol{z}}(\cdot)$ and $p_{t_{\text{cr}}|\boldsymbol{z}}$ are replaced by the unconditional probability density and unconditional cumulative distribution function of the corrosion initiation time, respectively. Eq. (70) is the age replacement model in maintenance optimization. In chloride environments, life-cycle cost analysis has been used to compare maintenance strategies and support maintenance decisions[15,54]. Following the same idea, this paper converts the costs of inspection, preventive maintenance, and corrective maintenance to present values. It then compares the discounted expected costs under two maintenance strategies: without inspection and with inspection. The $V(t)$ that minimizes $t$ is taken as the economically optimal maintenance time $t^*$. The optimal discounted expected cost at the optimal maintenance time is computed from $t^*$. The optimal discounted expected costs are computed for the two strategies, and their difference is the value of information (VOI).

For convenient comparison, the inspection cost $V_{\text{i}} = 1$, the preventive maintenance cost $V_{\text{m}}$, and the corrective maintenance cost $V_{\text{f}}$ are normalized relative to $V_{\text{i}}$. Under different cost ratio combinations, the optimal maintenance time, the optimal discounted expected cost, and the value of information (VOI) for the two maintenance strategies, without and with inspection, are listed in Table 13.

Table 13 Value of inspection information under normalized costs (illustrative)

| $V_{\mathrm{i}}:V_{\mathrm{m}}:V_{\mathrm{f}}$ | 1:10:100 | | 1:5:50 | | 1:20:200 | | 1:10:1000 | |
|---|---|---|---|---|---|---|---|---|
| Whether to inspect | No | Yes | No | Yes | No | Yes | No | Yes |
| $t^*$ (years) | 33.45 | 49.6 | 33.45 | 49.6 | 33.45 | 49.6 | 26.7 | 44.95 |
| $V(t^*)$ | 5.12 | 4.91 | 2.56 | 2.95 | 10.24 | 8.81 | 5.86 | 5.18 |
| VOI | +0.22 | | -0.39 | | +1.43 | | +0.68 | |

Table 13 shows that after inspection information is introduced, the economically optimal maintenance time is delayed from $26.70 \sim 33.45$ years to $44.95 \sim 49.60$ years. When the inspection cost is $5\%$ and $10\%$ of the maintenance cost, the VOI is positive, and inspection is recommended. When the inspection cost is $20\%$ of the maintenance cost, the VOI is negative, indicating that inspection is too expensive and is not recommended. The costs in Table 13 are normalized illustrative values and do not represent actual engineering costs. Therefore, this analysis only illustrates how cost ratios affect the direction of the decision.

# 7 Conclusions

This paper addresses uncertainty quantification of the corrosion initiation time of reinforcing steel induced by chloride ingress under measurement conditions. A conditional uncertainty quantification method, PCE-KCQ, is proposed. Under known measurement conditions, it provides the conditional mean and conditional standard deviation of the chloride concentration field and of the corrosion initiation time. It also provides the conditional probability density and conditional reliability of the corrosion initiation time. The proposed method uses RGPC to extract key conditions. It performs principal component decomposition on the covariance matrix of the measurement data. The principal components are ranked by the absolute value of their correlation coefficient with the target response. A small number of principal components closely related to the response are selected as key conditions. This reduces the conditional dimension and increases the effective sample size. On this basis, sparse PCE is used to approximate the target response and the concentration at each measurement point separately. Polynomial evaluation replaces sample-by-sample finite element solution. The offline sample library construction is decoupled from the online conditional evaluation, so that different measurement results can share the same offline sample library. The combination of key condition extraction and the PCE surrogate reduces the required sample size and number of finite element solves.

Numerical examples show that PCE-KCQ gives conditional means, conditional standard deviations, conditional probability densities, and conditional reliabilities close to the reference solutions with fewer finite element solves. Compared with direct KCQ, PCE-KCQ uses about 1/5 of the finite element solves in the three-dimensional example. Its conditional statistics remain of the same accuracy order as the reference solution. This indicates that the method achieves similar accuracy with fewer finite element solves. Compared with unconditional uncertainty quantification, introducing measurement information clearly reduces the dispersion of the stochastic response. The conditional standard deviations of the one- and two-dimensional examples decrease by about 57% and 72%, respectively. In the three-dimensional example, the conditional standard deviation of the earliest corrosion initiation time decreases from 31.74 years to 4.30 years. Reliability evaluation based on measurement conditions gives a more refined conditional reliability, closer to the actual state of the specific component. These results indicate that PCE-KCQ provides a feasible and efficient conditional uncertainty quantification method for evaluating the corrosion initiation time caused by chloride ingress under measurement conditions. It can provide a basis for inspection and maintenance decisions. At the engineering application level, the conditional reliability can be further converted into the maintenance trigger time under a target reliability. In the three-dimensional crossbeam example, at a target reliability of 0.90, inspection information delays the maintenance trigger time by about 10.5 years relative to the unconditional result. This provides a time basis for inspection and maintenance scheduling.

The proposed PCE-KCQ method applies not only to chloride diffusion problems. It can also be extended to problems involving both measurements and random factors, such as digital twins and structural health monitoring. The accuracy of the PCE surrogate is usually limited by response non-smoothness, random field dimension, and truncation order. Future work can adopt more flexible surrogates such as adaptive PCE and machine learning. Field inspection data can be used to verify the applicability of the method. Measurement information from multiple inspection times can also be incorporated sequentially into the conditional uncertainty quantification framework.